\documentclass[12pt,a4paper]{article}

\usepackage[margin=0.9in]{geometry}
\usepackage[english]{babel}
\usepackage{mathptmx}
\usepackage{amsmath,amsfonts}
\usepackage{graphicx}
\usepackage{fancyhdr}
\usepackage{booktabs,tabularx,multirow}
\usepackage{subcaption}
\usepackage[onehalfspacing]{setspace}
\usepackage{float}
\usepackage{pdflscape}
\usepackage{algorithm2e}
\usepackage{lineno}
\usepackage{csquotes}
\usepackage[style=apa,backend=biber]{biblatex}
\usepackage{xurl}
\usepackage[hypertexnames=false]{hyperref}

\begin{document}
\setlength{\headheight}{14.5pt}
\pagestyle{fancy}
\fancyhf{}
\fancyhead[R]{\thepage}
\renewcommand{\headrulewidth}{0pt}
\captionsetup[subfigure]{labelformat=empty}
\title{Encouraging Anticonformity Can Reduce Polarization in Divided Groups}
\author{
  Las Asimi Lumban Gaol Marbun$^{1,4}$, Arkadiusz Lipiecki$^{2}$, Barbara Kamińska$^{2}$,\\
  Katarzyna Sznajd-Weron$^{2,1}$, Mirta Galesic$^{1,3}$, Henrik Olsson$^{1,3}$,\\
  Sophie Lecheler$^{4}$, Gabriela Juncosa$^{1}$ \\ 
  \small $^{1}$Complexity Science Hub\\
  \small $^{2}$Department of Computational Social Science, Wrocław University of Science and Technology\\
  \small $^{3}$Santa Fe Institute\\
  \small $^{4}$Department of Communication, University of Vienna
}
\date{}

\begin{titlepage}
\maketitle
\thispagestyle{empty}
\begin{abstract}
When a collective is divided between two conflicting options for solving a problem, it can be trapped in a highly polarized state, unable to reach a decision. This can occur even when a middle-ground option exists that could satisfy both factions. Interaction between factions with opposing beliefs can help reduce polarization, but it is difficult to facilitate in the real world. Here, we test an alternative approach: encouraging anticonformity, that is, encouraging people to express beliefs that differ from the majority view in their group. A recent computational model of belief dynamics \parencite{lipiecki2025Depolarizing} predicted that anticonformity could reduce polarization by increasing support for middle-ground options. We tested this prediction and compared the effects of encouraging anticonformity with the effects of between-faction interactions and issue framing. In an online group experiment, $n=174$ groups of eight human participants expressed their beliefs about the best solution to a neighborhood dilemma. The dilemma had two extreme solutions and one middle-ground solution, and we framed it as either a nonpolitical or a political issue. Participants interacted with members of the same and/or different factions, and some received tips encouraging them to anticonform or conform. We found that between-faction interactions led to consensus at one of the extreme options, whereas encouraging anticonformity increased more support for the middle-ground option, even when the issue was framed as politically contentious.

\medskip
\noindent\textbf{Keywords:} polarization, anticonformity, q-voter model, group experiments
\end{abstract}
\end{titlepage}

\section{Introduction}
When collectives must choose between two extreme, conflicting options, they can find themselves in a deadlock. Should countries completely close their borders or allow unrestricted immigration? Should artificial intelligence be prohibited from replacing human workers or be allowed to replace them wherever possible? Public debates on such questions are often framed as choices between opposing extremes, even when less extreme solutions are available \parencite{jostCognitiveMotivationalMechanisms2022}. Could encouraging people to disagree help polarized groups find common ground? At first glance, this seems paradoxical. Yet polarization may persist not only because people disagree with those on the opposing side, but also because they tend to conform to the majority of their own group \parencite{turner_twenty-five_1998, asch1956StudiesIndependenceConformity, cialdini2004SocialInfluenceCompliance, hegselmann2002OpinionDynamicsBounded}. As a result, both factions may overlook the possibility of a middle-ground option.

Interactions between opposing groups have been considered as a possible way to reduce polarization \parencite{combs2023Reducing, deegan2015PositiveExpectationsEncourage}. However, such interactions do not always lead to more moderate positions, as disagreement between opposing beliefs can be perceived as threatening rather than as a constructive path to compromise \parencite{iyengarAffectNotIdeology2012a,websterIdeologicalFoundationsAffective2017c}. This may be further reinforced by the way contentious issues are framed in political debates and the media \parencite{brewerFramingValueWords2002, lechelerHowLongNews2016, lecheler2015MediatingRoleEmotions,voelkelMegastudyTesting252024c}. Discussions of such contentious issues, especially when they are perceived as oppositional or negative, can exacerbate preexisting negative feelings towards the outgroup \parencite{santoroPromisePitfallsCrosspartisan2022, wojcieszak2020CanInterpartyContact}. However, creating conditions in which members of opposing factions are willing and able to interact constructively can be challenging in the real world and at scale.

What if we encourage people to disagree with their group's majority, or in other words, anticonform? Such individuals can act as the "agents of change" \parencite{rogers1971book} who help depolarize society. By challenging the majority, they can prompt other group members to notice and consider different perspectives \parencite{willis1965, cottleReportingDemonstrationsChanging2008, kassingStressingOutDissent2011, jetten2014DevianceDissent}. Previous studies on minority influence have shown that persistent minorities can generally encourage their groups to consider more divergent solutions \parencite{nemethDevilsAdvocateAuthentic2001, moscoviciTheoryConversionBehavior1980, bazarovaMinorityInfluenceVirtual2012}. Building on this insight, here we explore the potential of anticonformists to promote previously unconsidered middle-ground options that can satisfy the opposing factions. However, going against the majority does not come naturally to most people \parencite{asch1956StudiesIndependenceConformity, mutz2002ConsequencesCross}. 
Therefore, it is still an open question whether people can be persuaded to express anticonformity at a scale sufficient to reduce polarization \parencite{sunsteinWhySocietiesNeed2005}.

It is not obvious that encouraging anticonformity would reduce polarization. Previous computational studies have shown that some forms of anticonformity can actually contribute to polarization \parencite{axelrodPreventingExtreme2021, siedleckiInterplayConformity2016}. While prior computational studies have mainly focused on forms of anticonformity that involve moving away from dissimilar views, anticonformity can also arise from a desire to stand out among those who share one’s views.
Recently, \textcite{lipiecki2022PolarizationThreestateQvoter, lipiecki2025Depolarizing} explored this second mechanism within a family of computational models and derived a counterintuitive prediction: encouraging anticonformity could reduce polarization by increasing support for middle-ground options. In model simulations, the prediction was confirmed across different assumptions about social influence. However, the models were necessarily based on simplified behavioral rules, leaving open the question of whether the predicted effect would also emerge in groups of real people.

Testing this prediction with human participants also addresses a broader challenge in the study of opinion dynamics. Computational models, many of which originate from statistical physics, have been widely used to study social influence and collective opinion formation \parencite{flache2017ModelsSocialInfluence,castellanoStatisticalPhysicsSocial2009c,starniniOpinionDynamicsStatistical2026}, but empirical tests of their predictions remain relatively rare. One challenge is that computational models often rely on assumptions that are difficult to reproduce in experiments involving human participants. We therefore had to adapt the model proposed by \textcite{lipiecki2025Depolarizing} to reflect the experimental setting (see \hyperref[sec:methods-computational-model]{Computational Model} for more details). For example, the original model included the bounded-confidence assumption, according to which individuals are influenced only by others whose opinions fall within a predefined confidence threshold \parencite{hegselmann2002OpinionDynamicsBounded}. In the experiment, we did not impose such restrictions on participants. Instead, we varied the political framing of the issue to examine whether it would affect people's willingness to consider substantially different opinions. We also modified several other assumptions concerning group size, interaction patterns, and opinion updating. We then ran new simulations to check whether the predicted depolarizing effect of anticonformity persisted under these modified assumptions. The results were encouraging, and allowed us to formulate and test specific hypotheses about the effects of anticonformity and between-faction interactions on polarization and support for middle-ground options, as described next.

\begin{figure}[htbp]
    \centering
    \includegraphics[width=\linewidth]{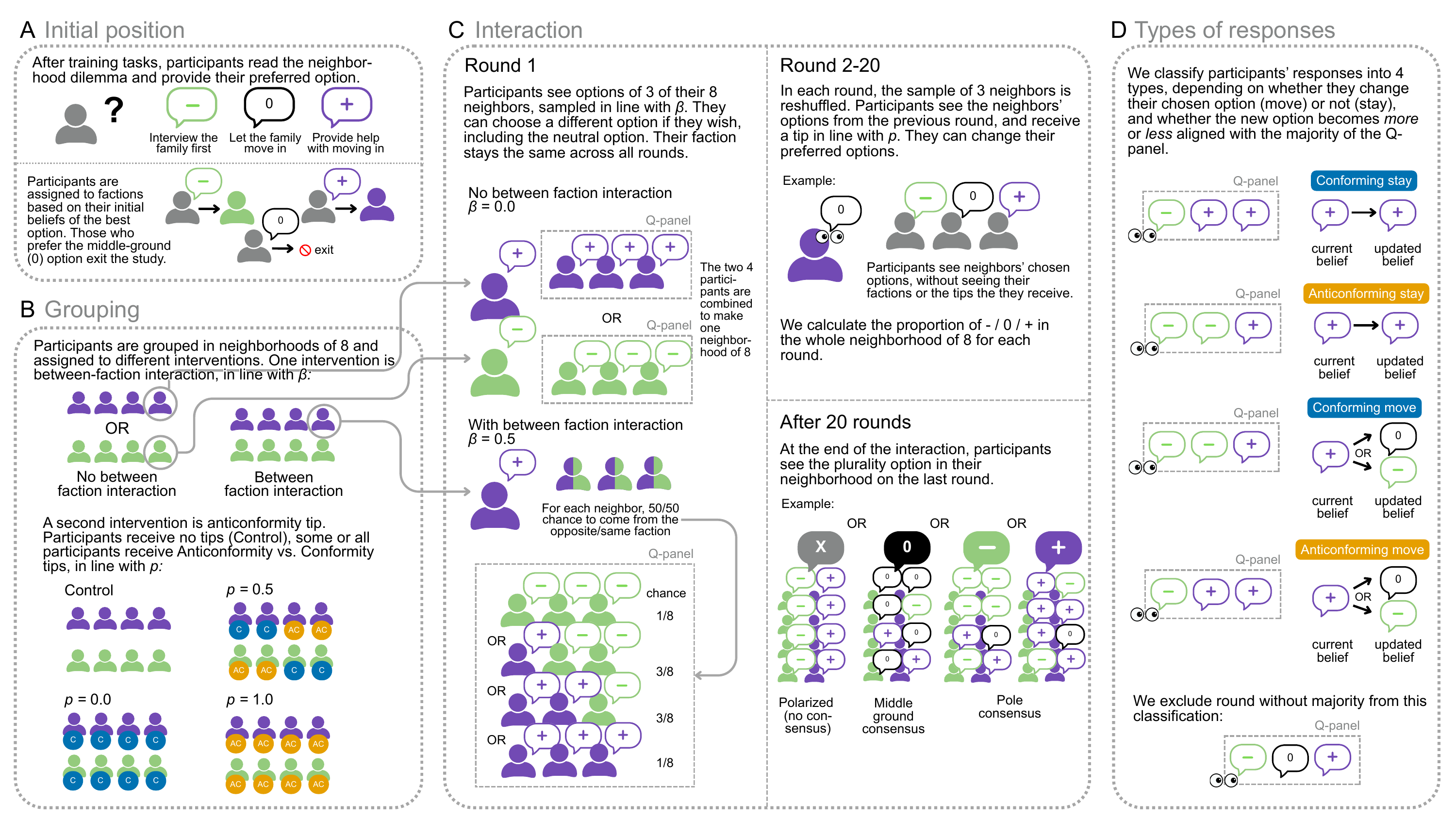}
    \captionsetup{font=footnotesize}
    \caption{Experimental flow (see \ref{sec:methods} for details): (A) eliciting initial beliefs about the best solution for the neighborhood dilemma and selecting participants with extreme beliefs, (B) grouping participants into experimental conditions receiving different combinations of interventions, (C) interaction phase where participants see the initial choices of three other participants from their neighborhoods (neighbors), (D) types of responses possible on each round with regards to their three neighbors. In (B), we show two of the three experimental interventions; a third intervention, issue framing (nonpolitical vs. political framing of the dilemma), is not shown for simplicity, as it only differs in the description of the dilemma.}
    \label{fig:experimental-setup}
\end{figure}

To examine whether anticonformity can reduce polarization and how it compares to between-faction interactions and issue framing, we conducted a large-scale group experiment involving participants divided in $n=174$ groups of eight participants ("neighborhoods"). Participants expressed their beliefs about which option is best to solve a neighborhood dilemma that required a collective decision. The dilemma was about whether to allow a new family to move into their neighborhood, a divisive issue selected in a series of pretests. Participants could choose between three options among which two were opposite extremes: interview the family first to see if they fit in with the neighborhood, or to go beyond accepting them by providing them help to move in. The middle-ground option was to allow the family to move in but not provide additional help (see details in \hyperref[sec:methods]{Methods}). To create an initially polarized neighborhood, we preselected participants to include only people who initially preferred one of the two extreme options. Over 20 rounds, participants saw choices of a subset of three other randomly sampled neighborhood members (see Figure \ref{fig:experimental-setup} panel C) and expressed their own belief about the best option. Participants were randomly assigned to one of the 16 experimental conditions (see Table \ref{tab:number-of-experimental-groups}), designed to compare three interventions to reduce polarization:

1) \textbf{Between-faction interaction}: Before the interaction, participants were sorted into two factions based on their initially preferred options. Interaction in this experiment was limited to displaying the preferred options of three other neighbors from the previous round, with no direct communication between participants. We varied whether they interacted only with neighbors from the same faction or also with neighbors from the opposing faction. In the latter case, each of the three neighbors was sampled with a 50\% chance of coming from the opposing faction. This corresponds to the parameter $\beta$ in the model of \textcite{lipiecki2025Depolarizing} ($\beta = 0.0$ or $0.5$). 

2) \textbf{Anticonformity}: Participants in experimental conditions received one of two short messages, or tips, encouraging them to conform with others ("Team Up") or to anticonform ("Stand Out", see Figure~\ref{fig:nudges}). In some conditions, everyone received only one type of tip, while in others, half of the participants received the conformity and half the anticonformity tip, in line with the parameter $p$ in the model of \textcite{lipiecki2025Depolarizing} which controls the proportion of people in the group who are anticonformists vs. conformists ($p = 0.0$, $0.5$, or $1.0$). Each participant saw the same type of tip throughout the experiment. Participants in the control group did not receive any tips. 

3) \textbf{Issue framing}: Half of the participants received the neighborhood dilemma without any political framing (the family moving in was described simply as "a new family") and half received it framed politically (the family was "an immigrant family"). A manipulation check confirmed that the second framing type was indeed perceived as as more politically charged ($M = 3.77$ on a 5-point scale, $SD = 1.03$) than the former ($M = 2.76$, $SD = 1.19$; see Table \ref{tab:manip_check_or} for details). By varying the framing, we expected that people will be more likely to stick with their initial beliefs when the framing was political \parencite{knoll2011FramingLabelsImmigration}. In other words, in the politically framed issue, people should be discouraged to consider beliefs that differ substantially from their own, consistent with the bounded confidence assumption of the model.

We posed four preregistered hypotheses (see preregistration \href{https://osf.io/bsmra/overview?view_only=2ffbd7b597d34975a5456592bc206023}{in OSF \nolinkurl{https://osf.io/bsmra/}}):

H1. Between-faction interaction will decrease polarization over rounds. 

H2. Anticonformity will decrease polarization over rounds, leading to a higher percentage of middle-ground options over rounds. 

H3. Without anticonformity, between-faction interaction will lead to a tendency to converge on one of the extreme options. With anticonformity added, there will be a tendency to converge on the middle-ground option.

H4. In conditions where the issue is framed as political, the tendency to converge on the middle-ground option will be smaller than in nonpolitical conditions.

\section{Results}
Our main outcomes are the proportion of participants in a neighborhood supporting the middle-ground option, and the polarization index calculated based on the proportion of participants in a neighborhood supporting each option (see Eqs. \ref{eq:concentration_formula} and \ref{eq:mu_formula} in Methods). 

\begin{figure}[htbp]
    \centering
    \captionsetup{font=footnotesize}
    \begin{subfigure}{\linewidth}
        \centering
            \includegraphics[width=\linewidth]{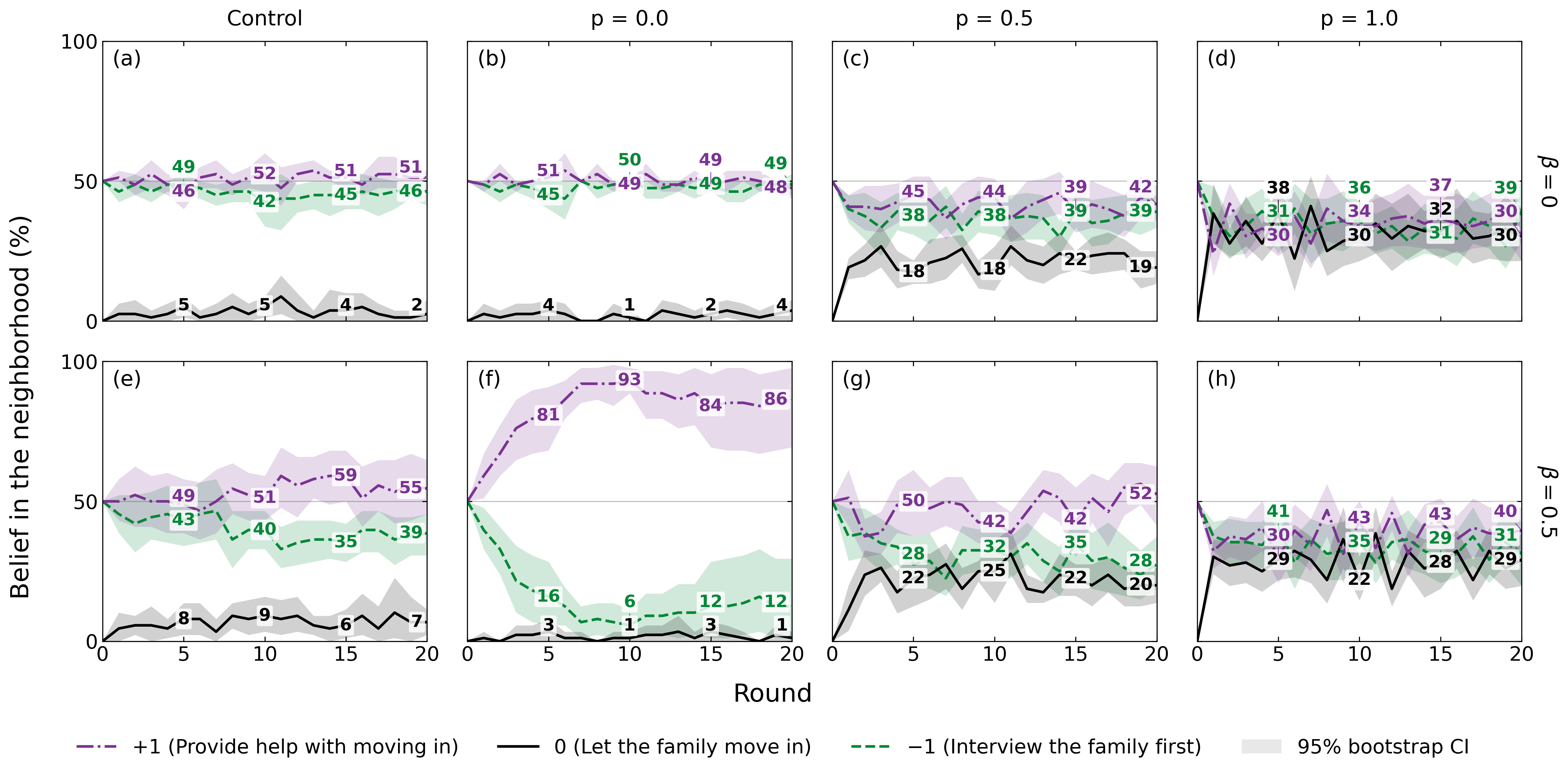}
        \caption{Nonpolitical framing}
        \label{fig:belief-dist-nonpol}
    \end{subfigure}
    \vspace{0.5cm} 
    \begin{subfigure}{\linewidth}
        \centering
        \includegraphics[width=\linewidth]{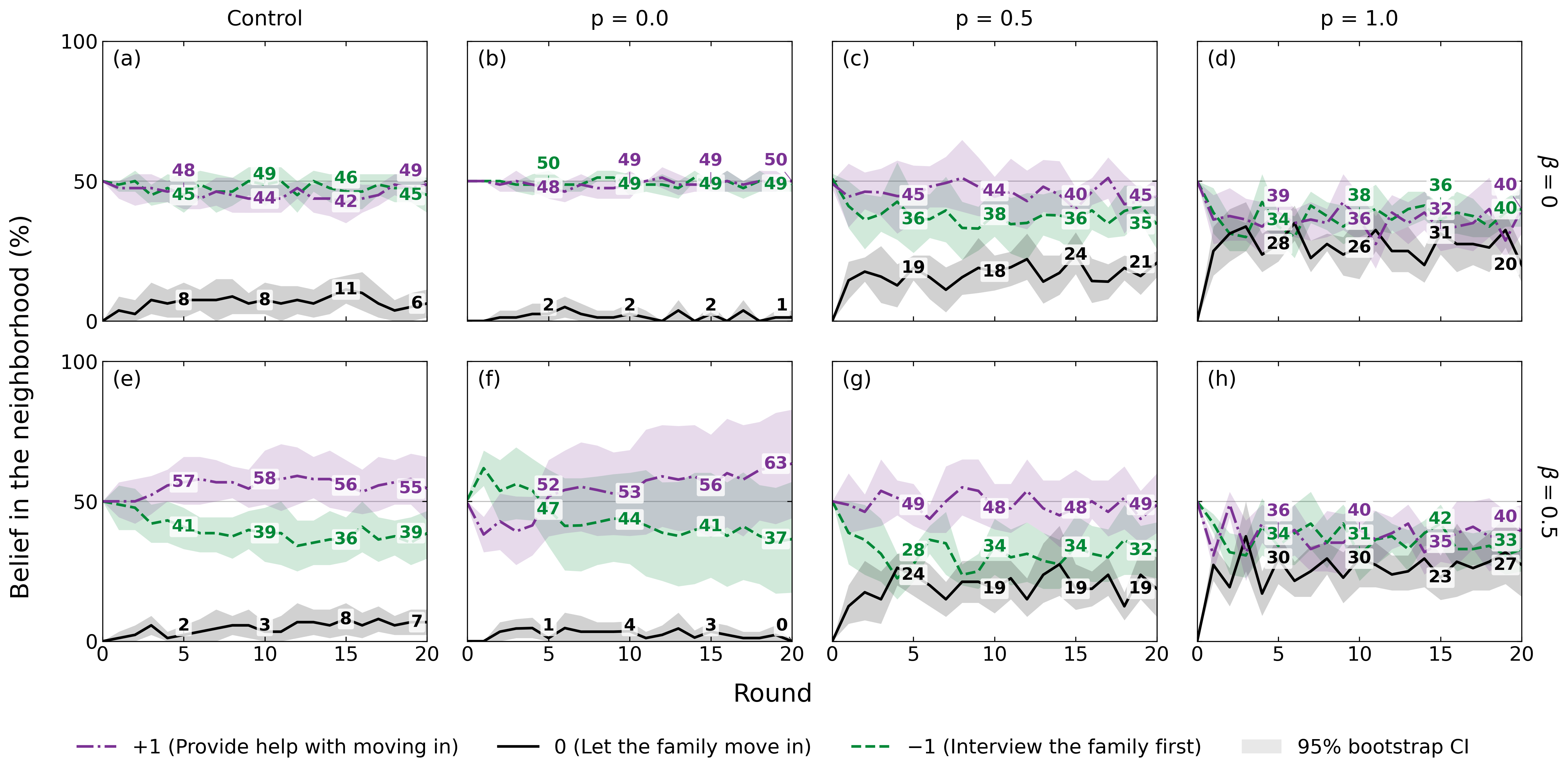}
        \caption{Political framing}
        \label{fig:belief-dist-pol}
    \end{subfigure}
    
    \caption{Belief distributions across different experimental conditions. Top half shows results for the nonpolitical, and bottom half for the political framing of the dilemma. In each half, panels (a)-(d) show conditions without between-faction interaction ($\beta$=0), and panels (e)-(h) show conditions with 50-50 chance to encounter participants from the other faction on each round ($\beta$=0.5). The left-most panels (a) and (e) show the control condition without any tips. Panels (b) and (f) show conditions in which all participants received conformity tip ($p$ = 0.0). Panels (c) and (g) show conditions in which half of the participants received anticonformity and half received a conformity tip ($p$ = 0.5). Panels (d) and (h) show conditions in which all participants received anticonformity tip ($p$ = 1.0).}
    \label{fig:overall-belief-distributions}
\end{figure}

\begin{figure}[htbp] %
    \centering
    \captionsetup{font=footnotesize}
        \centering
        \includegraphics[width=\linewidth]{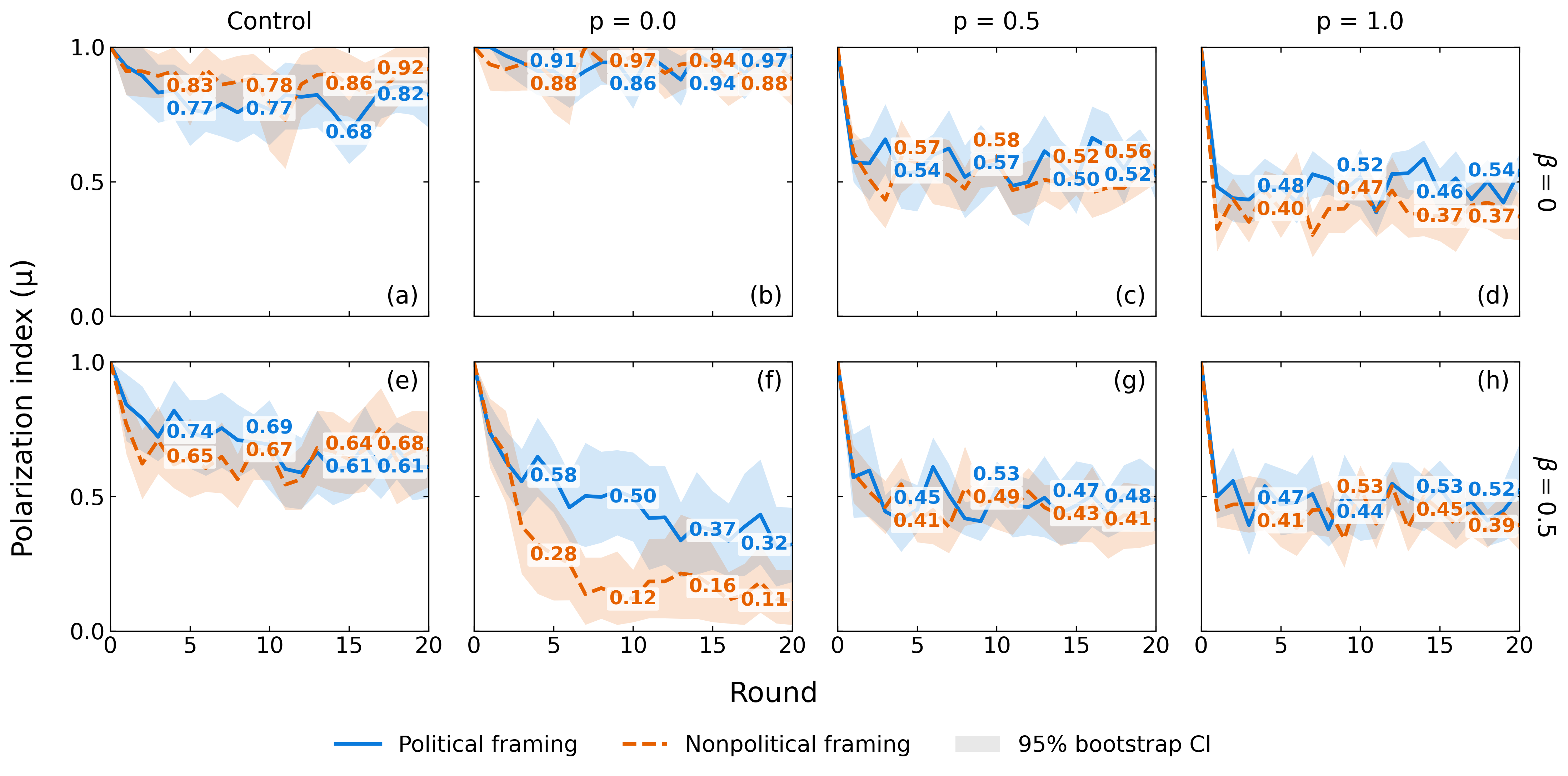}
       
    \caption{Polarization index across different experimental conditions, measured as split between two extreme beliefs (see equation in Methods, Eq. \ref{eq:mu_formula}). By design, each neighborhood started at maximum polarization, with individuals split evenly between two extreme beliefs (polarization index $\mu = 1$). When all individuals in the neighborhood supported the same option, either extreme or the middle-ground, the neighborhood reached consensus ($\mu = 0$). For the type of consensus in each condition, see Figure \ref{fig:overall-belief-distributions}.}
    \label{fig:overall-polarization-plots}
\end{figure}

\paragraph{Proportion of middle-ground options.} As shown in Figures \ref{fig:overall-belief-distributions} and \ref{fig:overall-polarization-plots}, anticonformity and between-faction interaction both influence belief dynamics and polarization, but in different ways. Without anticonformity, neighborhoods tend to remain polarized (as in panels (a), (b), and (e) in Figure \ref{fig:overall-belief-distributions}). An exception is nonpolitical framing under extreme conformity ($p$ = 0), in which neighborhoods converge to one of the extreme options (pole consensus in panel (f) in Figure \ref{fig:overall-belief-distributions}). Between-faction interaction without anticonformity otherwise has little effect in increasing the support for the middle-ground option. In contrast, anticonformity (panels (c), (d), (g), and (h) in Figure \ref{fig:overall-belief-distributions}) reduces polarization by introducing the middle-ground option throughout the interaction (see details in Table \ref{tab:glmm_results_r0_binomial_or}).

Averaged over conditions varying between-faction interactions and framing, over rounds anticonformity increased the probability of choosing the middle-ground option relative to the control condition (see Table \ref{tab:ame_anti_pooled}). When half of the participants received the anticonformity tip, the estimated probability increased by 14.5 percentage points (95\% Confidence Interval (CI) [11.61, 17.38]). When all participants received anticonformity tip, the effect was higher with a 23 percentage points increase (95\% CI [19.56, 26.52]). In contrast, as expected, when everyone received the conformity tip ($p$ = 0.0), the probability of choosing the middle ground was lower than in the control condition by 2.4 percentage points (95\% CI [-3.35, -1.54]). However, the effects varied across conditions, see Table \ref{tab:ame_anti_cond}.

\begin{figure}[H]
    \centering
    \begin{subfigure}[b]{0.49\linewidth}
        \centering
        \includegraphics[width=\linewidth]{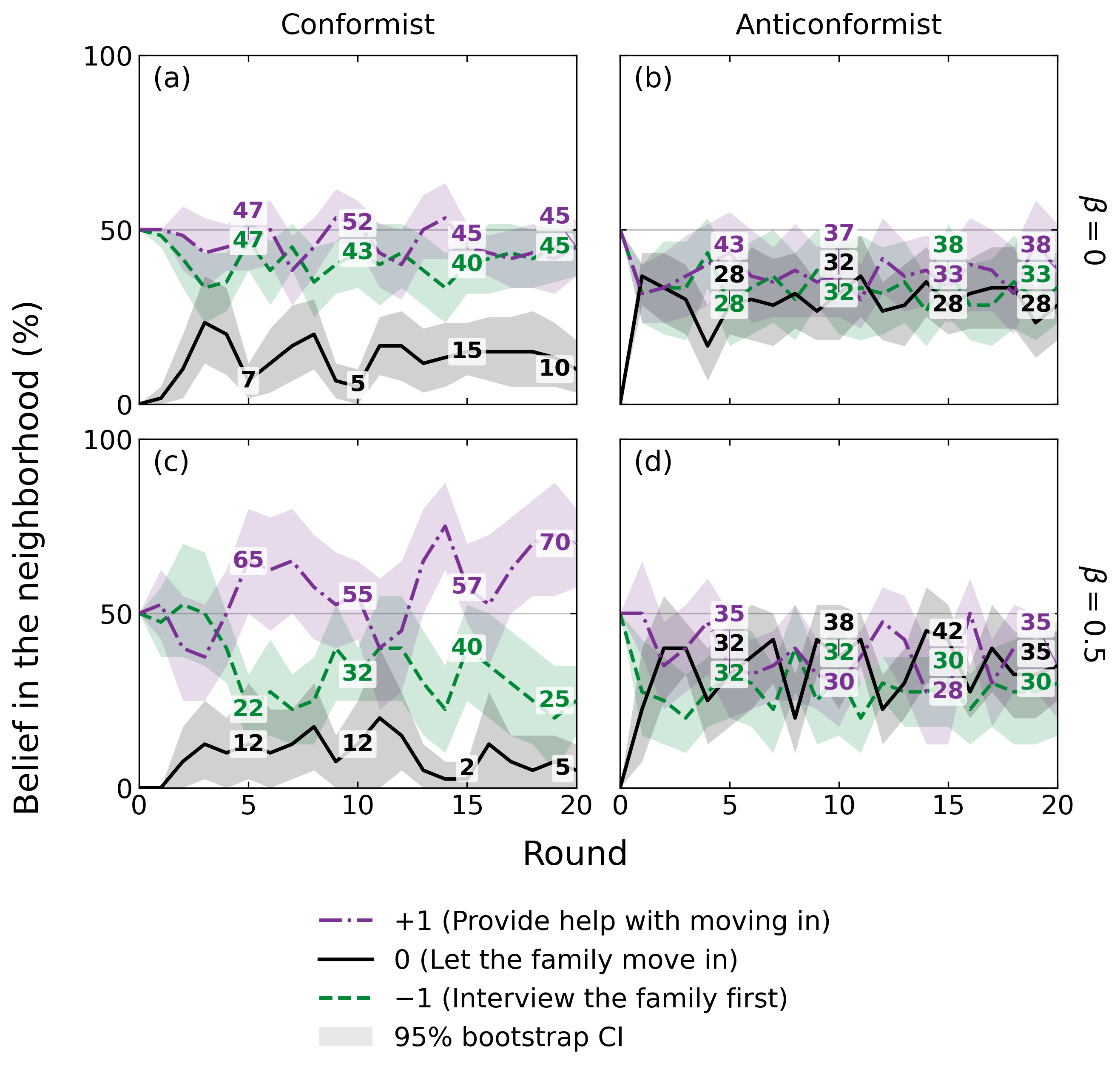}
        \captionsetup{font=footnotesize}
        \caption{Nonpolitical framing}
        \label{fig:belief-dist-p50-nonpol}
    \end{subfigure}
    \hfill
    \begin{subfigure}[b]{0.49\linewidth}
        \centering
        \includegraphics[width=\linewidth]{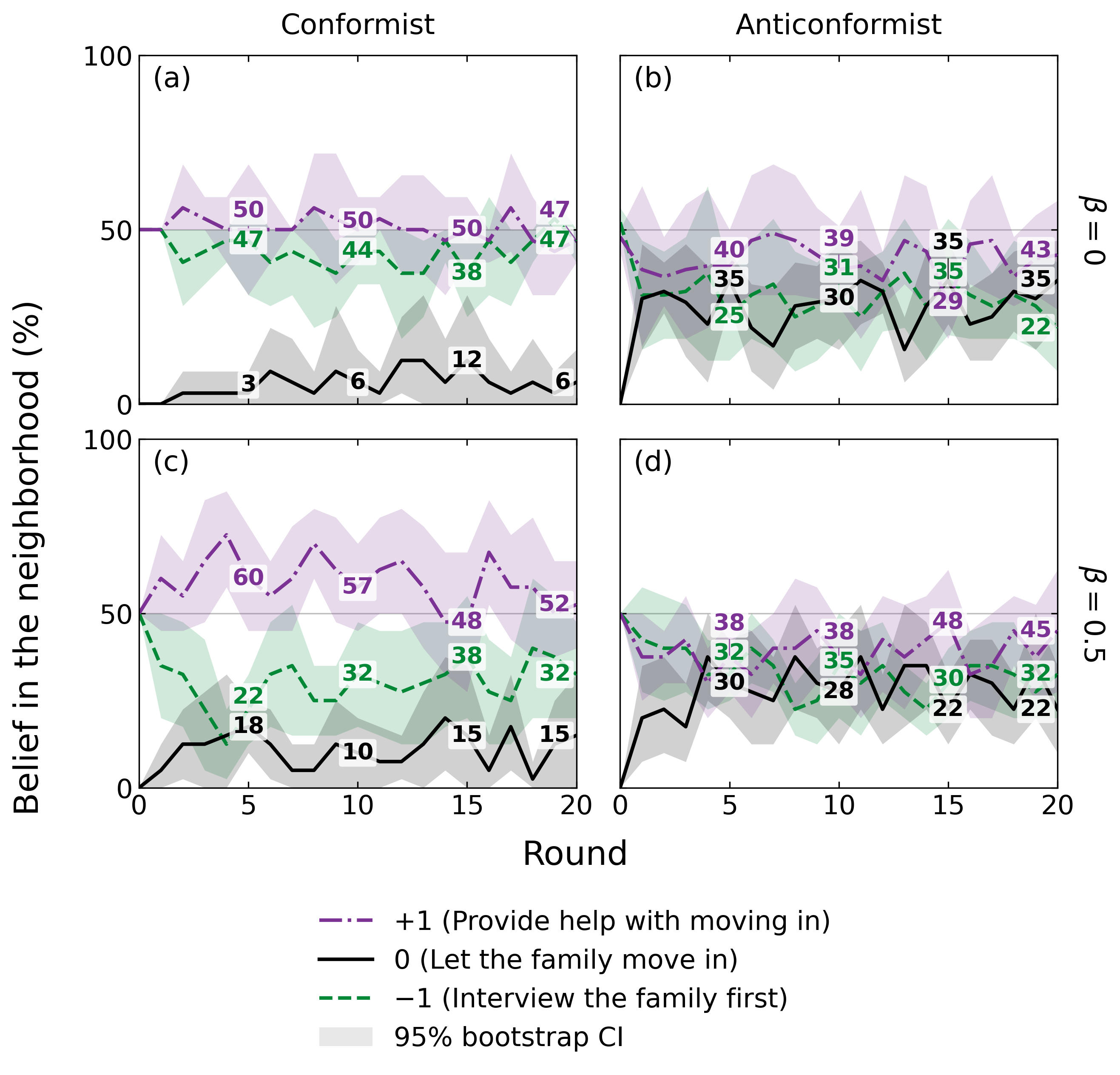}
        \captionsetup{font=footnotesize}
        \caption{Political framing}
        \label{fig:belief-dist-p50-pol}
    \end{subfigure}
    
    \captionsetup{font=footnotesize}
    \caption{Belief distributions for participants in neighborhoods in which half received the anticonformity and half conformity tip (the $p = 0.5$ conditions), with nonpolitical (left panels) and political framing of the dilemma (right panels). Panels (a) and (c) show results for participants who received conformity tip, and panels (b) and (d) show results for participants from the same neighborhoods who received anticonformity tip. Compared with conditions without anticonformity tip (panels (b) and (f) in Figure \ref{fig:overall-belief-distributions}), participants in neighborhoods with anticonformists show more middle-ground responses even when they received conformity tip.}
    \label{fig:combined-belief-dist}
\end{figure}

Importantly, the support for middle-ground option increased not only for participants who receive anticonformity tip, but also for those who receive conformity tip (Figure \ref{fig:combined-belief-dist}). Participants who receive the conformity tip behave differently depending on whether there are anticonformists present in the group or not (compare panels (a) and (c) in this figure with panels (b) and (f) in Figure \ref{fig:overall-belief-distributions}). This suggests that the mere presence of anticonformists in a mixed group is sufficient to change the behavior of conformists, multiplying anticonformists' effects through social interactions. Among participants who received the conformity tip, those in neighborhoods where half of the participants received the anticonformity tip ($p$ = 0.5) had substantially higher odds of choosing the middle-ground option than those in neighborhoods where everyone received the conformity tip ($p$ = 0.0).
On average, across framing and between-faction conditions, the presence of neighbors who received the anticonformity tip increased the probability of those receiving the conformity tip to choose the middle-ground option by 5.1 percentage points 95\% CI [2.54, 7.65] (see Table \ref{tab:glmm_results_binom_conformist}).

Taken together, apparently similar reduction in polarization (Figure \ref{fig:overall-polarization-plots}) is associated with a higher likelihood of increased middle-ground support with anticonformity than with between-faction interaction. This result qualitatively aligns with predictions of the model of \cite{lipiecki2025Depolarizing} (see also simulations in the Supplementary Information \ref{sec:simulations-model}) and is in line with hypotheses H1-H3.

Anticonformists were successful in fostering expression of middle-ground beliefs and reducing polarization in both nonpolitical and political framing (Figure \ref{fig:overall-belief-distributions}). This contrasts with our hypothesis H4 that political framing will reduce the effect of between-group interactions and anticonformity. With political framing, extreme beliefs also persisted in conditions with between-group interaction (see panels (e) and (f) in the last row of Figure \ref{fig:overall-belief-distributions}). The three-way interaction effect of anticonformity, between-faction interaction, and political framing on the proportion of middle-ground option was not reliable. That is, we found no evidence that the effect of anticonformity on choosing the middle-ground option differs between framing types in a way that depends on the level of between-faction interaction. To quantify this, we compared how much raising anticonformity from $\beta$ = 0 to $\beta$ = 0.5 increased proportion of the middle-ground option under each framing. This framing difference in the anticonformity effect was estimated to be 5.1 percentage points larger with political framing when $p=0.5$ (95\% CI [-6.55, 16.67]) and 5.8 percentage points larger when $p=1$ (95\% CI [-8.15, 19.74]). Thus, we find no statistically significant evidence of a framing difference  (see Table \ref{tab:ame_anti_3way})

\begin{figure}[htbp]
    \centering
    \includegraphics[width=\linewidth]{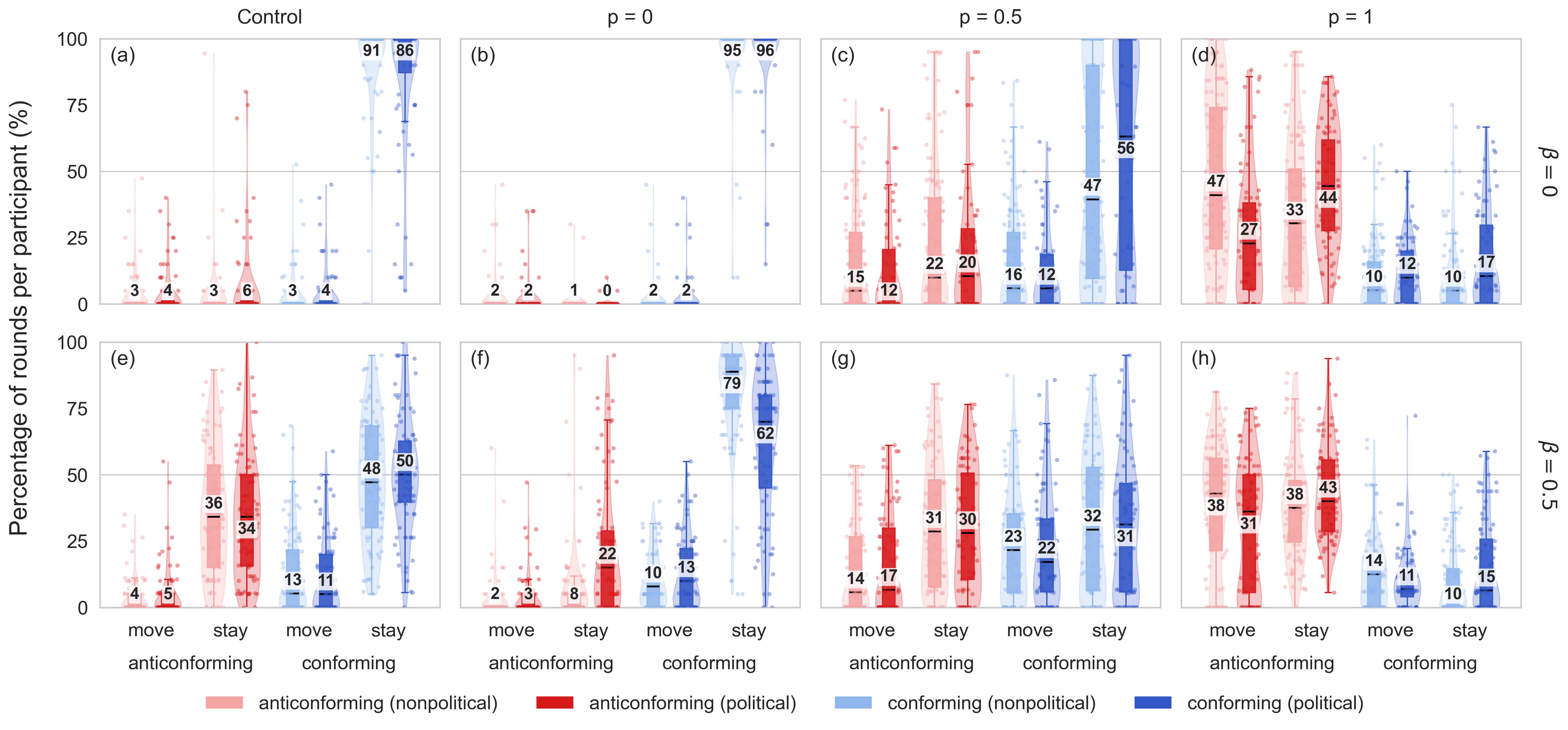}
    \captionsetup{font=footnotesize}
    \caption{Classification of responses on average in different conditions. For example, in panel (e) anticonforming stay is 36\% for nonpolitical framing: it means that participants in this condition respond with 'anticonforming stay' 36\% of the time. For the description of each response type, see Figure \ref{fig:experimental-setup}D. Panels are arranged by $\beta$ (row) $\times$ $p$ (column) where $\beta$ shows the probability of interacting with neighbors from opposing faction and $p$ shows the proportion of participants receiving the anticonformity (vs. conformity) tip in the neighborhood. At $p = 0.5$, as half of the participants received conformity tips and half received anticonformity tips, the summary statistics are calculated across both types of participants. Each dot represents the percentage of responses classified as anticonforming move, anticonforming stay, conforming move, or conforming stay, so the four values sum to 100\% for each participant. We excluded the rounds with no majority and the initial round in which participants had not seen the responses of their neighbors. The numbers are means of response percentages, and the boxes show their interquartile ranges with medians indicated as the black line. For how often participants behaved accordingly with regards to the tip received, see Figure \ref{fig:participant-adherence-to-tip}}
    \label{fig:response-classification}
\end{figure}

\paragraph{Response classification.} In each round, we measured how often each participant responded like a conformist or an anticonformist. We classified participants' responses into four different types, based on whether a participant's response aligned with the current majority in their group, and whether their response was different (move) or not (stay) compared to the previous round (see Figure \ref{fig:experimental-setup}D for details). We excluded rounds in which no option was in majority. As shown in Figure \ref{fig:response-classification}, while not all participants who received the anticonformity tip complied with it, their responses were noticeably different compared to the conditions without the anticonformity tip.

Specifically, Figure \ref{fig:response-classification} shows that in groups with no between-faction interaction and no tip (panel a) or with only conformity tip (b), participants largely kept their previous options, which were typically in majority of their group (\emph{conforming stay}). With between-faction interaction but without anticonformity tip (panels e and f), participants still kept their initial options, even when it did not correspond to the majority option in their group, as reflected in a higher proportion of \emph{anticonforming stay} responses compared to panels a and b. When anticonformity tips were introduced (panels c, d, g, and h), the proportion of anticonformist responses increased, in particular the  \emph{anticonforming move} responses. This pattern occurred already in the first round of the experiment (Figure \ref{fig:round1-response-classification}). Taken together, these results show that the anticonformity tip we used ("Stand out", see Figure \ref{fig:nudges}), although relatively subtle, was sufficient to shift expressed beliefs and the overall belief dynamics in the groups.

We also tested which factors were associated with anticonforming responses beyond the tip. To do that, we analyzed responses from participants who received the anticonformity tip in both $p=0.5$ and $p=1.0$ conditions. Among demographic variables, only gender was associated with anticonforming: men had higher odds than women (see Table \ref{tab:or_antic_demog_round}). Anticonforming happened less likely after all three neighbors chose the same option than after only two neighbors did so; Average Marginal Effects (AME) = -7.3 percentage points, 95\% CI [-9.95, -4.69]), suggesting that it was more difficult to go against a unanimous majority (see Table \ref{tab:or_antic_clearmaj}). These analyses were not preregistered so the analysis should be interpreted as exploratory.

\section{Discussion}

Our results show that anticonformity reduced polarization by promoting the expression of middle-ground beliefs. This effect extends beyond participants who received the anticonformity tip: conformists also expressed more middle-ground beliefs when anticonformists were present, suggesting that anticonformists’ influence was amplified through social interaction. These findings support the hypotheses H1-H3 based on the computational model of \textcite{lipiecki2025Depolarizing}.

Anticonformity increased middle-ground beliefs under both political and nonpolitical framing, contrary to H4. If anything, it became even more important in the political framing condition. Without anticonformity tips, in political framing condition both extreme beliefs persisted even when participants interacted across factions, while in nonpolitical framing the neighborhoods converged to one of the options, effectively reducing polarization (compare panels (f) in top and bottom part of Figure 2).

Between-faction interaction also contributed to changes in belief dynamics, although its effects differed from those of anticonformity. Interaction across factions has typically reduced polarization by bringing participants toward a shared position, but this position was always one of the extremes, not the middle-ground option. We acknowledge that, in real-world situations, not every social issue can be resolved by consenting to a middle ground. Nevertheless, the presence of group members who hold middle-ground perspectives may facilitate more productive discussions compared to groups whose members hold exclusively opposing positions. Temporarily maintaining divergent perspectives allows group members to explore alternative solutions, potentially leading to higher-quality outcomes in collective problem solving
\parencite{smaldino2024transientdiversity, zollman2010epistemic}.

The anticonformity tip promoted more anticonforming responses, as intended (Figure \ref{fig:response-classification}). Not all participants followed the tip: even when all of them received the tip to anticonform, less than half did so. Still, even this level of anticonforming was enough to induce depolarization and introduce the middle-ground option. However, the lower likelihood of anticonforming under a unanimous majority suggests that the effect may be smaller for issues on which the majority wins by a large proportion. Note that we did not offer any incentives to anticonform (unlike in e.g. \parencite{dvorak2024StrategicConformity}), as we wanted to test whether a subtle but relatively more scalable intervention approach can still result in depolarization.

Further work can explore how the effects of anticonformity depend on other social and cognitive factors. In our experiment, to enhance internal validity, the context of interaction and information about other participants was kept to a minimum. In the real world, however, interactions will be colored by the way people express themselves, signals of social identity, other topics introduced into the discussion, and many other aspects. Testing this intervention in a more realistic setting seems to be a natural next step. Another line of future work should investigate the effect of anticonformity in a static social network, where individuals interact with people they are already connected to \parencite{smallHowStableCore2015}, rather than with randomly assigned people as in the present study. Furthermore, the structural positions of anticonformists within these networks may affect the extent of their influence. Finally, it would be useful to explore further when someone decides to act as an anticonformist, and disentangling not caring about others' beliefs from purposively trying to be different \parencite{nail2013doublediamond}. 

These findings also invite a broader consideration of the practical and normative implications of anticonformity. The introduction of middle-ground options through anticonformity may encourage reconsideration of the current norms, although with a trade-off of longer time to reach a consensus. Disagreement may persist beyond the time available for deliberation, delaying urgently needed collective actions. More fundamentally, anticonforming to the established norm could potentially lead to an undesirable outcome depending on the direction of the proposed middle-ground alternative. For example, a challenge to freedom of expression may prevent the conditions that make dissent possible in the first place. Given that the judgements of what is considered good or bad are shaped by differing value systems that a group adheres to \parencite{grahamLiberalsConservatives2009}, it is important to ensure that the values of one group do not overshadow the perspectives of others.

In summary, anticonformity can be a promising intervention for reducing societal polarization. Even when just a few members express a belief that is different than majority view, societies can depolarize and converge to a middle-ground option, possibly inviting reconsideration of the established norm.

\section{Methods}
\label{sec:methods}
\subsection{Computational model}
\label{sec:methods-computational-model}
Our empirical study was inspired by the agent-based model proposed by \textcite{lipiecki2025Depolarizing}. In this model, a population of individuals is divided into two factions. Each individual has a fixed faction membership and holds one of three beliefs, -1, 0, or 1, which can change over time. Individuals update their beliefs through interactions with members of both their own and the opposing faction. In the model, this is implemented as random sequential updating, which approximates continuous-time dynamics. At each update, a randomly selected  individual forms a source of influence consisting of $Q$ agents drawn from the entire population. The parameter $\beta$ controls the frequency of between-faction interactions: with probability $\beta$, the other agents come from the other faction, and with probability $1-\beta$, from the individual’s own faction. 

In the original model, agents could respond to the group influence by either conformity or anticonformity. We considered two modeling approaches: dynamic and static. In the dynamic (annealed) approach, an agent's response type is selected randomly at each update: with probability $p$, the agent responds as an anticonformist; with complementary probability $1-p$, the agent responds as a conformist. In the static approach, which matches our experimental design, each agent’s response type remains fixed over time: a fraction $p$ of agents always responds with anticonformity, whereas the remaining fraction $1-p$ always responds with conformity. The model's results show that anticonformity consistently reduces polarization between the factions, regardless of the approach (dynamic or static) or the social-influence rule used (unanimity or a simple majority, under bounded or unbounded confidence; see below).

Every computational model relies on assumptions. In reality, we did not know precisely how people will behave in a given situation. For example, in an experimental setting, we did not know how much agreement is required to induce conformity, whether people respond only to unanimity, to a simple majority, or to some other threshold. We also did not know whether individuals can move directly from one extreme belief to the other within a single round or whether they change their beliefs gradually, first moving from an extreme position to the middle. In the model, this was explored by setting or removing so called 'bounded confidence' assumption (\cite{hegselmann2002OpinionDynamicsBounded}), whereby with bounded confidence the agents are influenced only those agents that were at maximum one step away from them in their beliefs, while without bounded confidence they could be influenced by anyone. More fundamentally, before conducting the experiment, we could not be certain that participants would change their beliefs at all under the experimental conditions.

The simulations therefore did not provide a single definitive representation of human behavior. Instead, they showed that the depolarizing effect of anticonformity was robust across several plausible versions of the model. This consistent result encouraged us to test the effect experimentally with real participants. 

Although the experimental design was inspired by the computational model, there were some technical differences between them, deriving mostly from the practical limitations related to conducting large scale experiments. Therefore, we developed a new agent-based model that better reflects the practical setup of the experiment and is still based on the same psychological principles and phenomena as the original computational framework. One of the main modifications was reducing the number of agents. It is common in simulation-based approaches to consider systems of thousands, and even hundreds of thousands, of interacting agents. However, within the experiment, we were confined to much smaller groups of eight people. Another adjustment relates to the updating procedure. While in the original model used random sequential updating, whereas the experiment participants updated their responses simultaneously, once per round. This led us to adopt synchronous updating for the adjusted model. Another major change was the assumption of unit belief shifts, i.e. not allowing the agents to change their belief directly from $-1$ to $1$ and vice versa. We did not want to impose this limitation on the participants, and we observed that people indeed sometimes changed their responses from one extreme to another. Thus, we relaxed this assumption and allowed agents to conform by simply assuming the majority belief and anticonform by selecting a random belief different from majority. Furthermore, we assumed the static approach for simulations, corresponding to the fixed tips assigned to experiment's participants. Therefore, the simulation results represent an idealized experiment, in which participants follow the tip at all times. We present the algorithm and the results for the adjusted model in the Supplementary Information and show that anticonformity retained its depolarizing effect under these conditions.

Whereas agents in the model were influenced either only by others with similar beliefs (bounded confidence) or by all others without restriction (unbounded confidence), we imposed no explicit restrictions on participants’ tolerance of opposing views in the experiment, to maintain ecological validity. Instead, we used nonpolitical and political framing of the dilemma to indirectly influence how tolerant some participants might be of very different beliefs. We expected that political framing to resemble the bounded confidence version of the model, by reducing the tolerance of opposing beliefs. For example, a participant holding a belief of +1 would not be influenced by someone holding a -1 belief. 

\subsection{Experimental design and procedure}
\label{sec:met:experiment_design}
In our online group experiment, conducted from November 2025 to May 2026, participants, recruited from Prolific, expressed and updated their preferred options for solving a neighborhood dilemma. In each of 20 rounds, participants saw which options three other participants had chosen and then indicated their own preferred option. The dilemma, whether to allow a new family to move in, was selected after several pretests as the one that produced relatively similar proportion of extreme options and lent itself to a more or less political framing. The experiment took on average 35 minutes to complete and consisted of several phases (for summary, see Figure \ref{fig:experimental-setup}, for page-by-page details see \href{https://osf.io/bsmra/files/shd9x?view_only=2ffbd7b597d34975a5456592bc206023}{https://osf.io/bsmra/files/shd9x}). 

At the start of the study, participants completed a training to get introduced to the task. They had to answer correctly, in a maximum of three attempts, comprehension questions, including how many neighbors there were on the screen, what belief had majority, and what the topic of the dilemma was. Those who did not pass the training were excluded. Participants in the conditions with tips had an additional training to make sure they understood what the tip meant. They had to select what following the majority meant for those receiving the conformity tip and what going against the majority meant for those receiving the anticonformity tip. 

After training, participants reported their initial belief about the best way to solve the dilemma: interview the family first (-1), accept the family (0), or help them move in (+1). Only those who chose one of the extreme options (-1 or +1) were invited to the main part of the experiment, which involved synchronous interactions with other participants, described as their neighbors. In this phase, participants shared their beliefs about the dilemma, and, depending on the experimental condition, might have received a tip to conform to what most others believed (Figure \ref{fig:nudge-conf}, or to go against the norm and be unique (to anticonform; Figure \ref{fig:nudge-anti}). They could use this information to change their belief in each round if they wished. 

In the interaction phase, participants were randomly assigned to one of the 16 experimental conditions (see Table \ref{tab:number-of-experimental-groups}). 

\begin{table}[H]
\centering
\caption{Experimental design and number of neighborhoods in each condition.}
\label{tab:number-of-experimental-groups}
\begin{tabularx}{\linewidth}{Xlcccc}
\toprule
& & \multicolumn{4}{c}{Between-faction interaction probability ($\beta$)} \\
\cmidrule(lr){3-6}
& & \multicolumn{2}{c}{No interaction ($\beta = 0$)}
& \multicolumn{2}{c}{Interaction ($\beta = 0.5$)} \\
\cmidrule(lr){3-4} \cmidrule(lr){5-6}
& Issue framing & Nonpolitical & Political & Nonpolitical & Political \\
\midrule
\multirow{4}{*}{\parbox[t]{3.5cm}{\raggedright Proportion ($p$) receiving anticonformity vs.\ conformity tip}}
& Control (no tip) & 10 & 10 & 11 & 11 \\
& 0                & 10 & 10 & 11 & 11 \\
& 0.5              & 15 & 8  & 10 & 10 \\
& 1                & 14 & 10 & 12 & 11 \\
\bottomrule
\end{tabularx}
\end{table}

We used 2 (levels of between-faction interactions) x 4 (levels of anticonformity) x 2 (issue framings) between-subjects design to test the effect of different interventions in repeated interactions over 20 rounds, as described next.

\textbf{1) Between-faction interaction} ($\beta$ = 0.0, 0.5)
Participants were assigned to a neighborhood of eight people consisting of two factions of four people sharing the same initial extreme belief (either -1 or +1) about the dilemma. The manipulation is described in the main text. On any given round a participant A could see a participant B, but the participant B might not have seen participant A. 

\textbf{2) Anticonformity tip} ($p$ = 0.0, 0.5, 1.0, control) 
To induce anticonformity, during the interaction, some proportion participants (determined by $p$) received a tip encouraging them to “Stand Out”, while in the control condition, participants did not receive any type of tip, as described in the main text. Similarly to the model, $p$ is the proportion of participants in the groups who were supposed to be anticonformists vs. conformists ($1-p$). We ensured a balanced proportion of anticonformists and conformists across factions. For example, when $p$ = 0.5, there are two anticonformists and two conformists from both faction -1 and from faction +1. To prevent demand effects, participants did not receive bonus (or were penalized) for following (or not following) the tip. Participants had a training session before the interaction to indicate if they understood what option to choose if they followed the tip they just read. As this is only a suggestion, we did not disqualify participant who did not answer correctly with respect to the tip received.

\textbf{3) Issue framing} Half of the participants received a dilemma in which the family moving in was described neutrally ("from a different background"), while the other half received a dilemma mentioning that the new family moving in was an "immigrant family". We tested whether political framing affected perceived political charge using a cumulative link (proportional-odds) model with a logit link. Participants in the political framing condition rated the dilemma as more politically charged ($n$ = 646) compared to those in the nonpolitical framing condition ($n$ = 744). The political framing was associated with substantially higher odds of a higher political charge rating (Table~\ref{tab:manip_check_or}), increasing the probability of rating the dilemma as politically charged with 'Strongly Agree' by 16.85 percentage points (95\% CI [14.14, 19.55]) and decreasing the probability of answering 'Strongly disagree' by 13.01 percentage points (95\% CI [-15.22, -10.80]) (Table~\ref{tab:manip_check_ame}).

We developed the experimental setup in oTree, an open-source behavioural research platform based in Python and HTML \parencite{chenOTreeOpensourcePlatform2016}. The study was reviewed and approved by Research Ethics Committee of the Wrocław University of Science and Technology (No. O-25-33 of 21-05-2025). 

\subsection{Participants}
 
We recruited a total of N = 1,390 participants from the US Prolific pool \parencite{prolificProlific2026}, of which 55\% were women, 65\% had at least a university degree, 55\% lived from a suburban neighborhood, and 47\% identified as politically liberal) (see descriptive comparison of each condition in Section \ref{sec:descriptive-population}). In accordance with our preregistration, we excluded two participants who were away from the interaction too often. Participants had to be at least 18 years old and reside in the US. We estimated the sample size based on power analyses assuming a medium to large effect, resulting in at least 10 neighborhoods per experimental condition (read more in Supplementary Section \ref{sec:Sample-size-and-power}). However, after removing some participants that did not meet the criteria, one condition ($\beta=0$, $p=0.5$, political framing) was left with only eight neighborhoods. As preregistered, we expected that some participants could have missed answering in certain rounds because each round had a time limit to keep the group moving forward. When this happened, we sent automated answers that corresponded to the answer participants would have given if they were following the tip (anticonformist or conformist). In other words, in the conditions with tips, the automatic answers corresponded to either anticonformists or conformists, according to the participant's assigned tip. We set a preregistered threshold for a neighborhood to have no more than 2 participants who did not answer more than 10 of the rounds.

Participation in the training phase was rewarded by \$0.40. If we could not find enough participants to form a group and proceed to the main experiment, we paid those who waited up to 20 minutes \$2.01. Full participation in the experiment was rewarded with \$4.72 in total.

\subsection{Analyses}
\label{sec:Analyses}
\paragraph{Measured outcomes.}
At each round, we measured support for each belief, polarization index, shape of belief distribution, and several other variables as defined in Table \ref{tab:measured_variables}. After the interaction phase, participants were shown the plurality vote in their neighborhood. Support for each belief is calculated by counting of how many people in one neighborhood who are in favor for the belief -1, 0, and 1. The proportion of support for each belief is reflected in the polarization index ($\mu$). The index is the highest ($\mu = 1$) when support is balanced between the two opposing beliefs (-1 and +1) and the lowest ($\mu = 0$) when either one of the options is supported by everyone in the neighborhood, in other words, they reach a consensus. A neighborhood consensus may be achieved by agreeing on one of the extremes (Pole Consensus) or on the middle-ground option (Middle-ground Consensus).

We calculate concentration $c_{iX}(t)$ for each belief $i$ (-1, 0, +1) at time $t$ ($c_i$) as follows:
\begin{equation}
    \centering
     c_{iX}(t) := \frac{N_{iX}(t)}{N} 
    \captionsetup{font=footnotesize}
    \label{eq:concentration_formula}
\end{equation}
    
The formula for calculating polarization index ($\mu$) is as follows:
\begin{equation}
  \mu = \frac{1 - |c_{-1} - c_1|}{2}
  \left( \frac{c_1}{c_0 + c_1} + \frac{c_{-1}}{c_{-1} + c_0} \right)
  \label{eq:mu_formula}
\end{equation}
where a ratio was set to 0 whenever its denominator was zero, i.e.,
$\frac{c_1}{c_0 + c_1} := 0$ if $c_0 + c_1 = 0$ and
$\frac{c_{-1}}{c_{-1} + c_0} := 0$ if $c_{-1} + c_0 = 0$.

\paragraph{Statistical procedures.}
We investigated all hypotheses using qualitative analyses of figures of different trends (see Results section) and quantitative statistical analysis of those trends. The main dependent variable was the proportion of middle-ground (zero) beliefs in neighborhood, calculated at every rounds and per condition. A secondary dependent variable was polarization index (see Table \ref{tab:measured_variables}). We conducted statistical analyses of the proportion of middle-ground beliefs and the polarization index over rounds. We used R package \texttt{glmer} to fit multilevel mixed linear models with neighborhoods as units of analyses and 20 rounds of expressed beliefs within each neighborhood and R package \texttt{marginaleffects} to calculate the average marginal effects. We modeled the proportion of middle-ground responses using a binomial distribution and the polarization index with a Gaussian distribution. As preregistered, we included main effects and all interactions of dummy variables for all experimental interventions, and we modeled the effect of  rounds with natural cubic splines to account for the nonlinear change of dependent variables over rounds (see details on Supplementary Section \ref{sec:explanation-model-choice}). We also allowed for a random intercept to account for between-neighborhood variation. 

\paragraph{Predictors of the statistical models.}
Each neighborhood $i$ was assigned to one experimental condition for all rounds.
$\mathrm{Interaction}_i$ represents the probability of the neighbors coming from the other faction, allowing between-faction interaction ($\beta = 0.5$ vs.\ the reference $\beta = 0$). $\mathrm{Framing}_i$ represents the framing of the task (political vs.\ the reference, nonpolitical). $\mathrm{Anti}_i$ is the anticonformity level, entered as three dummy variables ($p = 0.0$, $0.5$, $1.0$) with the control condition (no anticonformity tip) as the reference; every term containing $\mathrm{Anti}_i$ therefore represents three coefficients, one per level.
$\mathrm{Round}_t = \boldsymbol{\delta}^{\top}\mathbf{s}(t)$ represents a natural cubic spline of round number, with interior knots at rounds 5, 10 and 15. It enters additively and does not interact with the experimental conditions. Both models share these linear predictors. Each neighborhood $i$ also has its own random intercept, ($u_i$), which follows a normal distribution with mean zero and variance ($\sigma_u^2$), such that ($u_i \sim \mathcal{N}(0, \sigma_u^2)$).

\begin{align}
  \eta_{it} ={}& \gamma_0
    + \mathrm{Round}_{t}
    + \gamma_1\,\mathrm{Anti}_i
    + \gamma_2\,\mathrm{Interaction}_i
    + \gamma_3\,\mathrm{Framing}_i \nonumber \\
  &+ \gamma_4\,(\mathrm{Anti}_i \times \mathrm{Interaction}_i)
    + \gamma_5\,(\mathrm{Anti}_i \times \mathrm{Framing}_i)
    + \gamma_6\,(\mathrm{Interaction}_i \times \mathrm{Framing}_i) \nonumber \\
  &+ \gamma_7\,(\mathrm{Anti}_i \times \mathrm{Interaction}_i \times \mathrm{Framing}_i)
    + u_i .
  \label{eq:linpred}
\end{align}

\paragraph{Proportion of middle-ground choices ($r_0$).}
Let $Y_{it}$ be the number of participants in neighborhood $i$ choosing the middle-ground
option in round $t$, out of $n_{it}$ participants:
\begin{equation}
  Y_{it} \sim \mathrm{Binomial}(n_{it}, \pi_{it}), \qquad
  \operatorname{logit}(\pi_{it}) = \eta_{it}.
\end{equation}

\paragraph{Polarization index ($\mu$).}
Let $\mu_{it}$ be the polarization index of neighborhood $i$ in round $t$:
\begin{equation}
  \mu_{it} = \eta_{it} + \varepsilon_{it}, \qquad \varepsilon_{it} \sim \mathcal{N}(0, \sigma^2).
\end{equation}
with $\varepsilon_{it} \sim \mathcal{N}(0, \sigma^2)$,
where $u_i$ (inside $\eta_{it}$) and $\varepsilon_{it}$ are independent.\\

See Table \ref{tab:glmm_results_r0_binomial_or} and Table \ref{tab:lmm_results_pi_gaussian_best} for more details of the results.

\subsection{Data and code availability}
All experimental data is publicly available in an anonymized format, as well as the codes producing the figures and regression models on: \href{https://github.com/lasasimi/Anticonformity-Experiment-Public}{\nolinkurl{https://github.com/lasasimi/Anticonformity-Experiment-Public}}
The code to reproduce the computational model is available on: \href{https://github.com/lipiecki/anticonformity-sims}{\nolinkurl{https://github.com/lipiecki/anticonformity-sims}}

\subsection{Acknowledgement}
This work has been supported by the ERC Advanced Grant COLLADAPT 101140741, the Austrian Research Promotion Agency FFG grant 873927, and the OPUS LAP/Weave project funded by Austrian Science Fund \nolinkurl{10.55776/PIN2028524} and Polish National Science Centre \nolinkurl{2023/51/I/HS6/02269}.

\newpage
\printbibliography

\clearpage
\appendix

\setcounter{section}{0}
\renewcommand{\thesection}{S\arabic{section}}

\setcounter{figure}{0}
\renewcommand{\thefigure}{S\arabic{figure}}

\setcounter{table}{0}
\renewcommand{\thetable}{S\arabic{table}}

\part*{Supplementary Materials}
\maketitle

\linenumbers

\section{Introduction}
\subsection{Replication materials}
The code to reproduce the computational model is available on: \href{https://github.com/lipiecki/anticonformity-sims}{\nolinkurl{https://github.com/lipiecki/anticonformity-sims}}. The experimental program, preprocessing code, plotting code, and simulation code can be accessed in \href{https://github.com/lasasimi/Anticonformity-Experiment-Public}{\nolinkurl{https://github.com/lasasimi/Anticonformity-Experiment-Public}}. To see how the experiment was shown to the participant, point at the directory of where the \texttt{settings.py} is in and run \texttt{otree devserver} in the terminal. How the experiment is displayed can be viewed in a PDF format through this link: \href{https://osf.io/bsmra/files/shd9x?view_only=2ffbd7b597d34975a5456592bc206023}{https://osf.io/bsmra/files/shd9x}. The preprocessing code is necessary because the raw experimental data are stored in wide format, with each session recorded in a separate CSV file. That code functions to aggregate all the session data into a single long-format CSV file and match participants into neighborhoods. 

\subsection{Preregistration}
We split the preregistration into three parts. The first preregistration covers the initial 4 conditions for the study (nonpolitical framing, for both between-faction interactions conditions and $p$ = 0.00 and $p$ = 0.50) \href{https://osf.io/nfvxq/overview?view_only=b91297b10a754bdcb5e6e6a0ad4a00a0}{https://osf.io/nfvxq}. The second preregistration covers the rest of the nonpolitical conditions ($p$ = 1 and control) \href{https://osf.io/9brwj/overview?view_only=fc36dacd86d34adb88f7e547d8975013}{https://osf.io/9brwj} while the third preregistration covers the conditions with political framing type 
\href{https://osf.io/bsmra/overview?view_only=2ffbd7b597d34975a5456592bc206023}{https://osf.io/bsmra}.

\section{Pilot studies}
We conducted several pilot studies to find the best dilemma that meet the criteria of: 1) splitting participants into two opposing factions 2) having a distinct reported political charge for the two types of framing, 3) plausibly enabling participants to change their expressed beliefs over the rounds. We did multiple pilot studies conducted in Prolific \parencite{prolificProlific2026} for US participants from June-October 2025. We initially drafted 15 dilemmas with the same structure: stating the problem in two sentences, and have three short response options (two extreme and one middle-ground). 

In the first pilot study, we only tested the dilemma without the interactive part (N = 60). To get the belief distribution for each dilemma, we asked participants to read the dilemma and choose one option out of the -1, 0, +1 and when there was no 0 option. Each participant only reads one type of framing. We picked the three best dilemmas to further test the difference in the next pilot study. 

In the second pilot study, we included the interactive part of the study and measured self-reported politically charged and emotionally charged questions for these dilemmas. We tested different types of tips (conformity, anticonformity, and no tips) using a between-subject design to see if participants responded to the tip (N = 120). We then iteratively refined the grouping mechanism across several additional pilot studies to identify the optimal waiting period (20 minutes) and data collection window on the Prolific platform (4-8 PM EST). 

\section{Detailed Information on Participant Recruitment}
\subsection{Sample size and Power}
\label{sec:Sample-size-and-power}
In order to determine the sample size, we have to decide what effect size that we are interested to meaningfully observe. We based the effect size estimates on simulation results' to calculate Cohen's d which is the absolute difference between two conditions' round-level means, divided by their pooled round-level standard deviation. In the simulation, we assume that each neighborhood has 8 people and it runs over 50 rounds. To take into account uncertainty, we used conservative parameters in terms of the between-faction interaction and proportion of anticonformists (both were 0.2 instead of accurately reflecting the 0.5 and 1.0). In some rounds, the Cohen's d were not estimable due to the repeated observations are almost identical, so the round-level standard deviation is close to 0. In this case, we used the raw mean difference. In the end, due to the big variations of the Cohen's d across comparisons, we decided to use $d$ = 2 which resulted into a sample size of 10 for 90\% statistical power. The line is plotted using G*Power 3.1.9.7.

\begin{figure}[H]
     \centering
     \captionsetup{font=footnotesize}
         \includegraphics[width=0.8\textwidth]{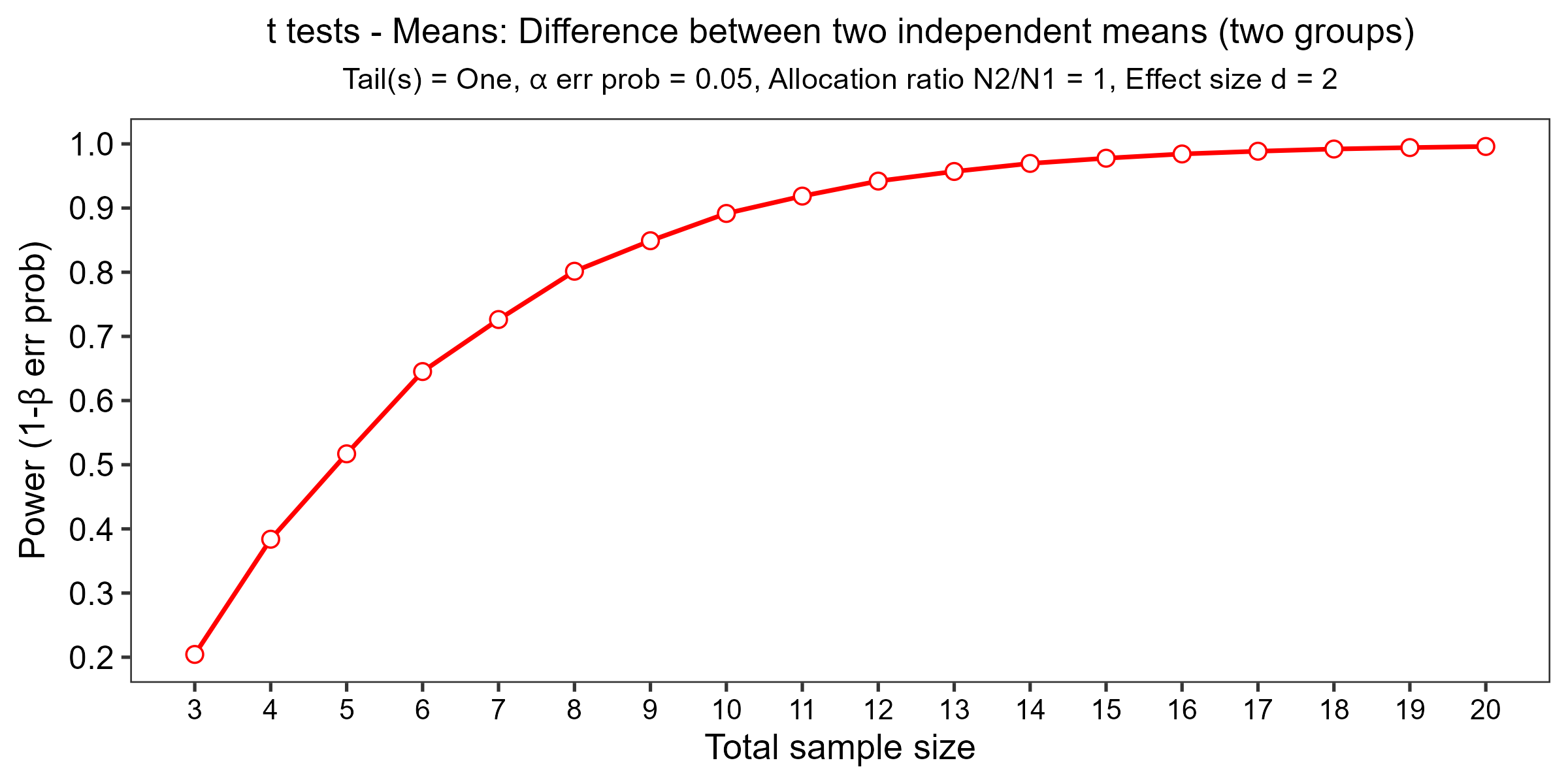}
         \caption{Power analysis related to the sample size.}
     \label{fig:power}
\end{figure}

\subsection{Recruitment and Exclusion Criteria}
We recruited participants from Prolific \parencite{prolificProlific2026}. The participants had to be residing in the US with a minimum age of 18. In the presurvey, the participants had to pass some training tasks to ensure that they have the intended understanding of the dilemma. Three statements were displayed about a sample dilemma and participants had to answer correctly which statements are true or false within three attempts. When participants failed to answer correctly, they were not be able to participate in the next phase. 

We initially conducted both the presurvey and interaction phases in a single run. Halfway throughout the data collection, we splitted the presurvey and the interaction part into two studies to increase the chance of forming a neighborhood as we need people to come at around the same time. In the first part, we only collected the data for the presurvey where participants stated their initial preferred option. We then reinvited them for the interaction part if they answered in the extremes (either -1 or +1) at a specific time later to increase the chance of being grouped.

There were no meaningful demographic differences between participants recruited using the first vs. second methods of recruitment. 

\begin{figure}
    \centering
    \includegraphics[width=0.8\linewidth]{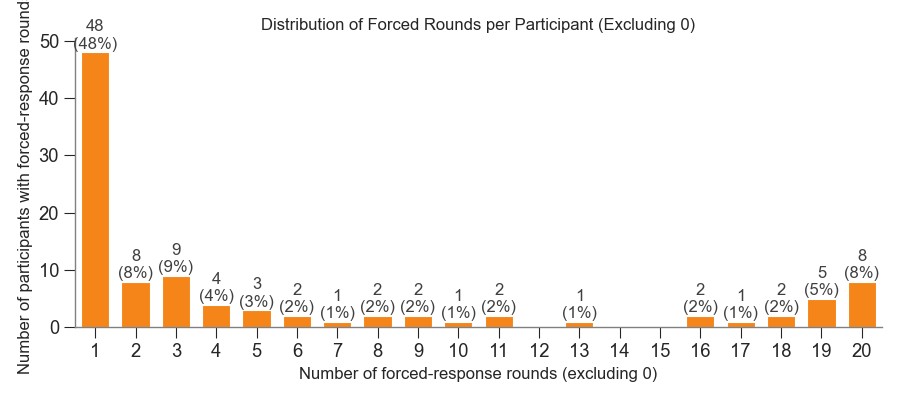}
    \caption{Distribution of rounds with forced-responses}
    \label{fig:forced_rounds_distribution_no0}
\end{figure}

It can happen that some participants left the study in between the rounds. When it happens, their responses will be automated based on the type of tip they received. This is done to enable other participants in the same neighborhood to continue to the next rounds. The automated responses happened in 7.3\% of participants (see Figure \ref{fig:forced_rounds_distribution_no0}. However, the majority of those participants were only away for 1 round (3.5\%). In sum, the total of participant $\times$ rounds automated responses was 2\%.  When participants had at least 10 out of 20 rounds as automated answers, we flagged such participant. If a neighborhood had more than 2 such participants, we excluded the whole neighborhood from the dataset, in accordance to our preregistered analysis plan. Although we tried to disable multiple participation, there were still some participants entered the study more than once. We kept only the first entry for these participants and removed the rest. In the political conditions, there were two such participants. The removal resulted into having two neighborhoods with only 7 participants.

\subsection{Constructing a Neighborhood}
To create a neighborhood, we matched participants with a first come first serve method. Participants did the first part of the study to indicate their initial preferred option about the dilemma and waited for a maximum of 20 minutes. During this waiting period, the experimental program regularly checked if there are already four people with the initial option of -1 and other four people with +1 options. When this happened, the program matched these eight people into a neighborhood and assigned a random condition for the whole group. If after 15 minutes this condition could not be met, the program matched either four people with -1 or four people with +1 to construct half of the neighborhoods in conditions without between-faction interactions. Afterwards, we matched the four participants with -1 option with another four +1 option of the same condition in a sequential order. This matching occurs in the preprocessing step.

\subsection{Descriptive Characteristics of Final Study Population}
\label{sec:descriptive-population}
We recorded demographic variables from self-reported answers in the presurvey phase. We did a randomized allocation on which condition the participant received and the distribution of the demographic information seems to be generally not meaningfully different. Here are the distribution of the sample across different conditions:
\begin{figure}[p]
    \centering
    \includegraphics[width=\linewidth,height=0.19\textheight,keepaspectratio]{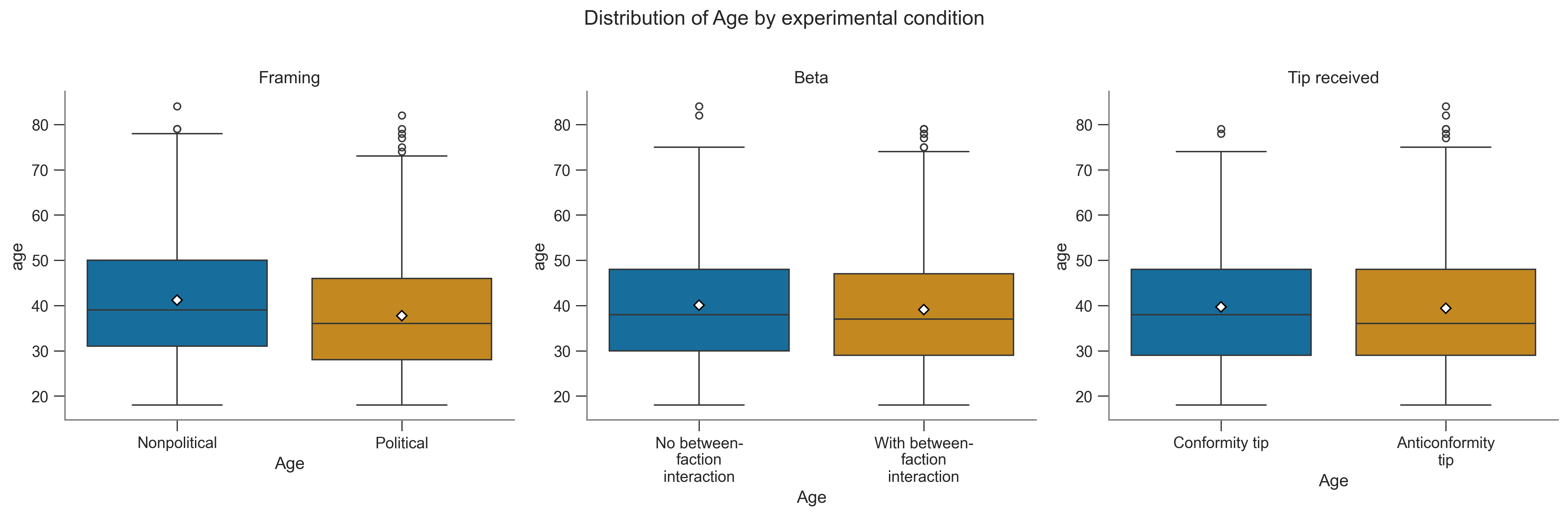}\par\vspace{-2pt}
    \includegraphics[width=\linewidth,height=0.19\textheight,keepaspectratio]{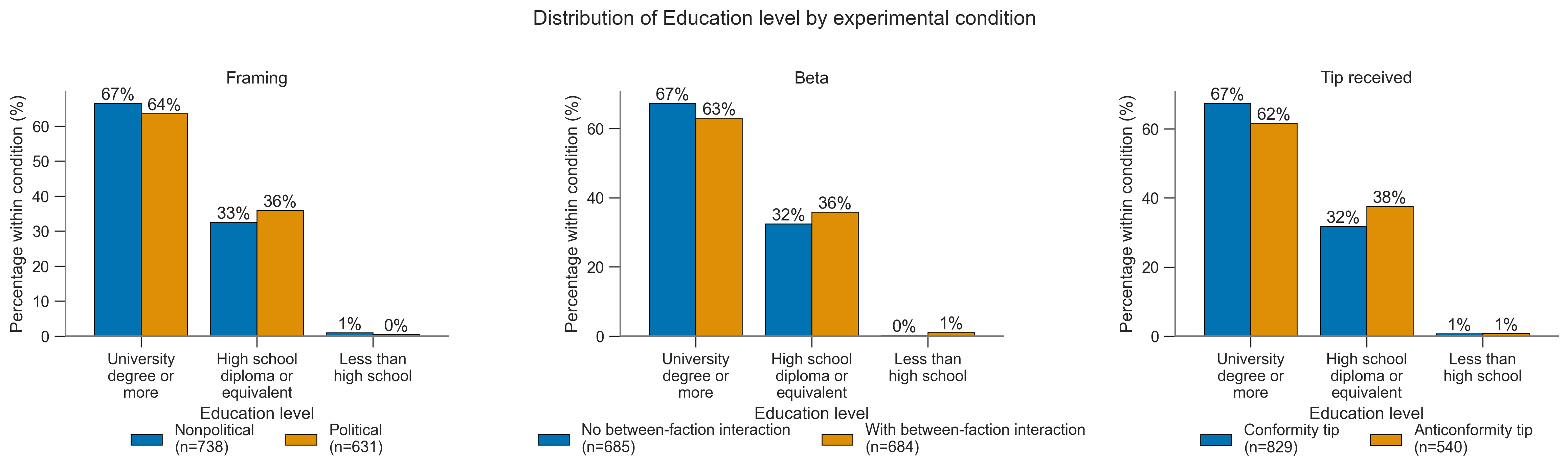}\par\vspace{-2pt}
    \includegraphics[width=\linewidth,height=0.19\textheight,keepaspectratio]{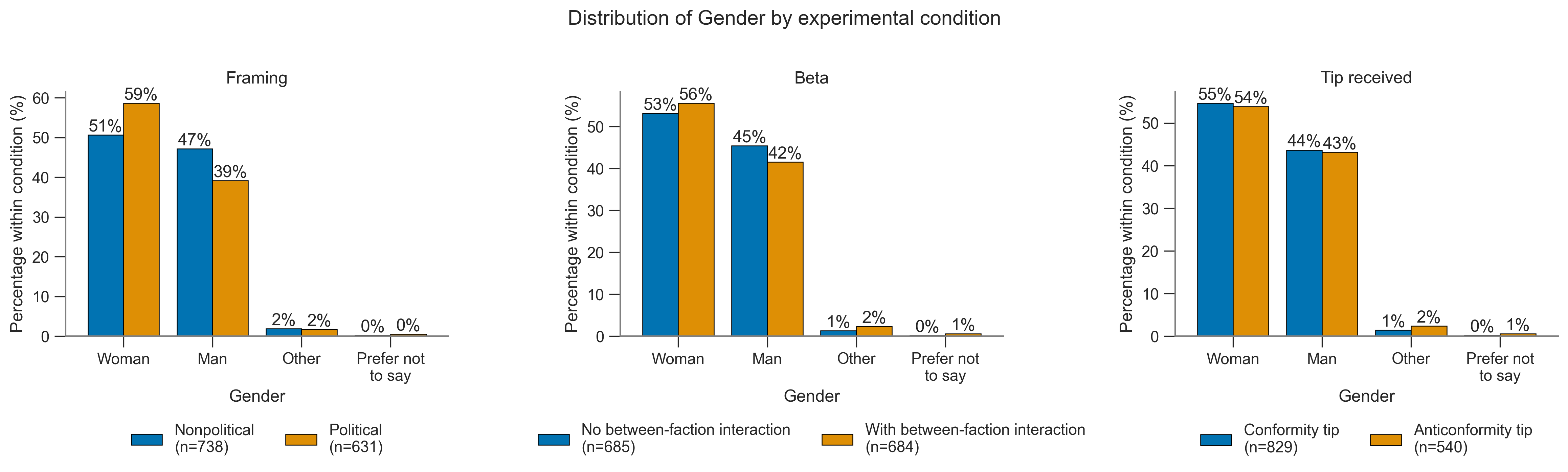}\par\vspace{-2pt}
    \includegraphics[width=\linewidth,height=0.19\textheight,keepaspectratio]{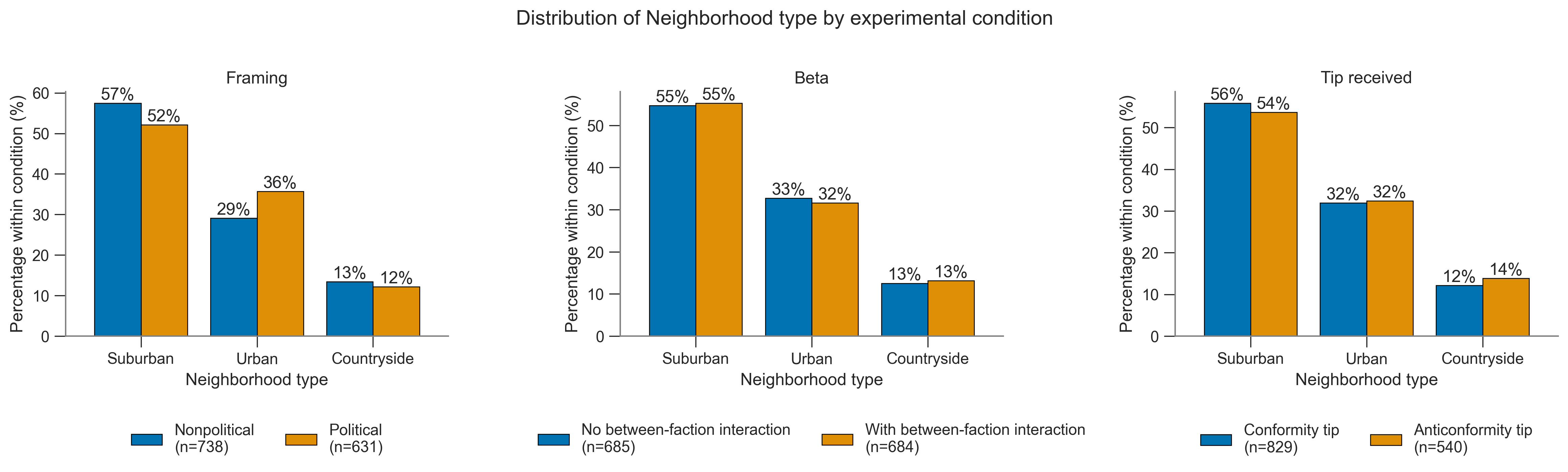}\par\vspace{-2pt}
    \includegraphics[width=\linewidth,height=0.19\textheight,keepaspectratio]{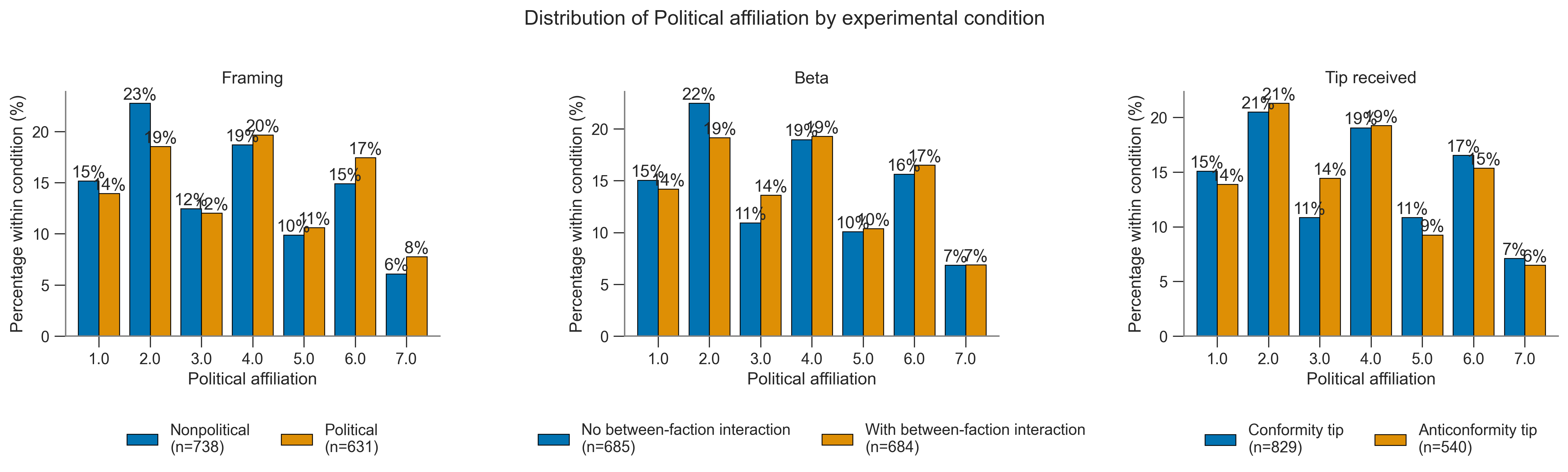}
    \caption{Demographic characteristics across experimental conditions.}
    \label{fig:demog_all_conditions}
\end{figure}

\begin{landscape}

\begin{table}[htbp]
\centering
\caption{Participant sociodemographic characteristics across the 16 experimental conditions (2 Framing $\times$ 2 Between-faction interaction $\times$ 4 Anticonformity tip).}
\label{tab:balance_conditions}

\resizebox{\linewidth}{!}{
\begin{tabular}{llcccccccclrrcc}
\toprule
Variable & Category & F=1/B=0.0/A=0 & F=1/B=0.0/A=1 & F=1/B=0.5/A=0 & F=1/B=0.5/A=1 & F=2/B=0.0/A=0 & F=2/B=0.0/A=1 & F=2/B=0.5/A=0 & F=2/B=0.5/A=1 & Test & Statistic & $df$ & $p$ & Sig. \\
\midrule
 & N (participants) & 219 & 170 & 214 & 135 & 186 & 110 & 210 & 125 &  &  &  &  &  \\
age & Mean (SD) & 42.24 (13.91) & 39.89 (12.53) & 41.23 (13.12) & 40.88 (15.59) & 37.85 (12.04) & 39.68 (13.52) & 37.08 (12.30) & 36.84 (14.07) & One-way ANOVA & 4.19 & 7, 1361 & $<$.001 & *** \\
gender & Man & 52.5\% & 45.3\% & 41.6\% & 49.6\% & 38.7\% & 42.7\% & 41.0\% & 33.6\% & Chi-square & 29.25 & 21 & .151 &  \\
gender & Other & 0.9\% & 1.8\% & 2.3\% & 3.0\% & 1.1\% & 1.8\% & 1.4\% & 3.2\% &  &  &  &  &  \\
gender & Prefer not to say & 0.0\% & 0.0\% & 0.0\% & 1.5\% & 0.5\% & 0.0\% & 0.5\% & 0.8\% &  &  &  &  &  \\
gender & Woman & 46.6\% & 52.9\% & 56.1\% & 45.9\% & 59.7\% & 55.5\% & 57.1\% & 62.4\% &  &  &  &  &  \\
edu\_lvl & High school diploma or equivalent & 26.9\% & 33.5\% & 33.6\% & 38.5\% & 33.3\% & 40.0\% & 33.8\% & 40.0\% & Chi-square & 27.65 & 14 & .028 & * \\
edu\_lvl & Less than high school & 0.5\% & 0.6\% & 2.3\% & 0.0\% & 0.0\% & 0.0\% & 0.0\% & 2.4\% &  &  &  &  &  \\
edu\_lvl & University degree or more & 72.6\% & 65.9\% & 64.0\% & 61.5\% & 66.7\% & 60.0\% & 66.2\% & 57.6\% &  &  &  &  &  \\
neigh\_type & Countryside & 13.2\% & 13.5\% & 14.5\% & 11.9\% & 9.1\% & 15.5\% & 11.4\% & 15.2\% & Chi-square & 16.19 & 14 & .352 &  \\
neigh\_type & Suburban & 59.8\% & 51.8\% & 55.6\% & 63.7\% & 54.8\% & 49.1\% & 52.9\% & 49.6\% &  &  &  &  &  \\
neigh\_type & Urban & 26.9\% & 34.7\% & 29.9\% & 24.4\% & 36.0\% & 35.5\% & 35.7\% & 35.2\% &  &  &  &  &  \\
pol\_aff & 1.0 & 15.1\% & 16.5\% & 15.0\% & 14.1\% & 15.6\% & 11.8\% & 14.8\% & 12.0\% & Chi-square & 34.92 & 42 & .772 &  \\
pol\_aff & 2.0 & 26.9\% & 25.3\% & 18.2\% & 20.0\% & 18.3\% & 16.4\% & 18.1\% & 21.6\% &  &  &  &  &  \\
pol\_aff & 3.0 & 6.8\% & 13.5\% & 12.6\% & 20.0\% & 12.4\% & 12.7\% & 11.9\% & 11.2\% &  &  &  &  &  \\
pol\_aff & 4.0 & 19.6\% & 15.3\% & 18.7\% & 21.5\% & 18.8\% & 23.6\% & 19.0\% & 18.4\% &  &  &  &  &  \\
pol\_aff & 5.0 & 10.0\% & 10.6\% & 11.2\% & 6.7\% & 10.2\% & 9.1\% & 11.9\% & 10.4\% &  &  &  &  &  \\
pol\_aff & 6.0 & 16.0\% & 12.9\% & 17.3\% & 11.9\% & 16.1\% & 18.2\% & 16.7\% & 20.0\% &  &  &  &  &  \\
pol\_aff & 7.0 & 5.5\% & 5.9\% & 7.0\% & 5.9\% & 8.6\% & 8.2\% & 7.6\% & 6.4\% &  &  &  &  &  \\

\bottomrule
\end{tabular}
}

\vspace{2pt}
\parbox{\linewidth}{\footnotesize \textit{Note.} Cell values are column percentages within each condition for categorical variables and Mean (SD) for age. F/B/A label the Framing, Between-faction interaction, and Anticonformity tip levels of each of the 16 conditions. Pol\_aff is an abbreviation of political affiliation with 1 being 'extremely liberal' and 7 being 'extremely conservative'. Test statistics are chi-square tests of independence (categorical variables) or one-way ANOVA (age) comparing all 16 conditions jointly; $p$-values are FDR-corrected (Benjamini--Hochberg) across the 7 demographic variables. * $p<.05$, ** $p<.01$, *** $p<.001$.}
\end{table}
\end{landscape}

\section{Tips}
\label{sec:Supp-Nudges}

\begin{figure}[H]
     \centering
     \captionsetup{font=footnotesize}
     \begin{subfigure}[b]{0.7\textwidth}
         \centering
         \includegraphics[width=\textwidth]{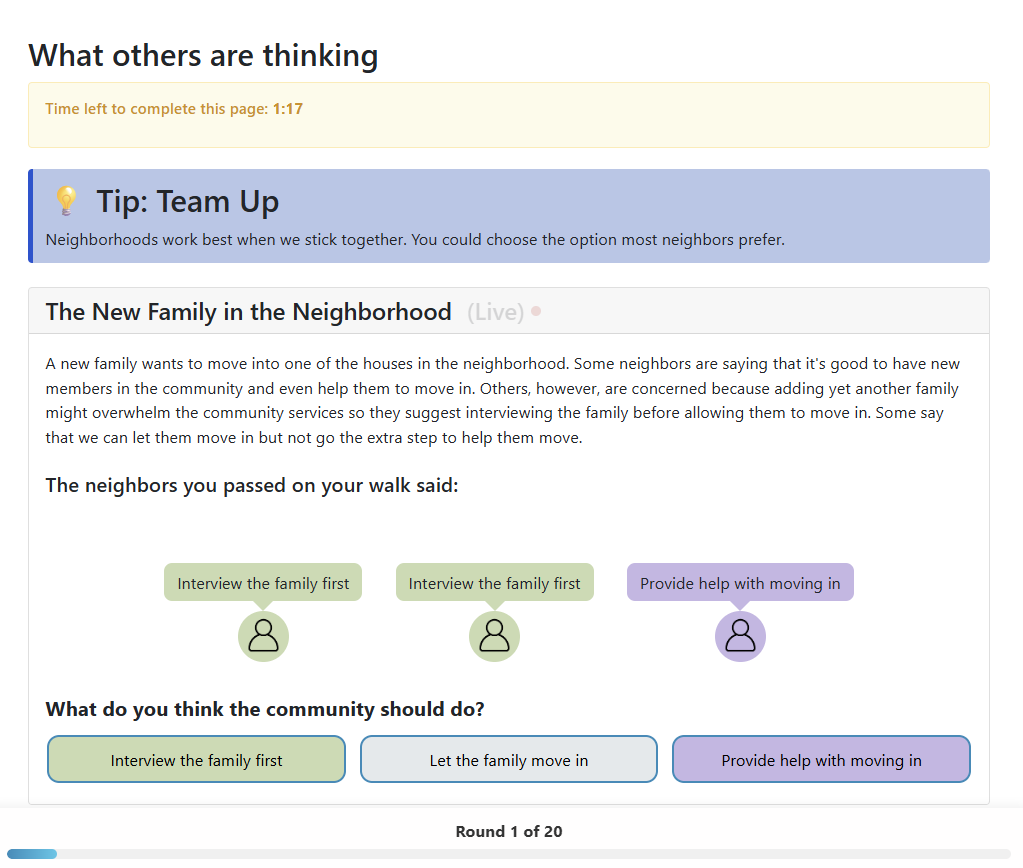}
         \caption{Conformity tip}
         \label{fig:nudge-conf}
     \end{subfigure}
     \hfill 
     \begin{subfigure}[b]{0.7\textwidth}
         \centering
         \includegraphics[width=\textwidth]{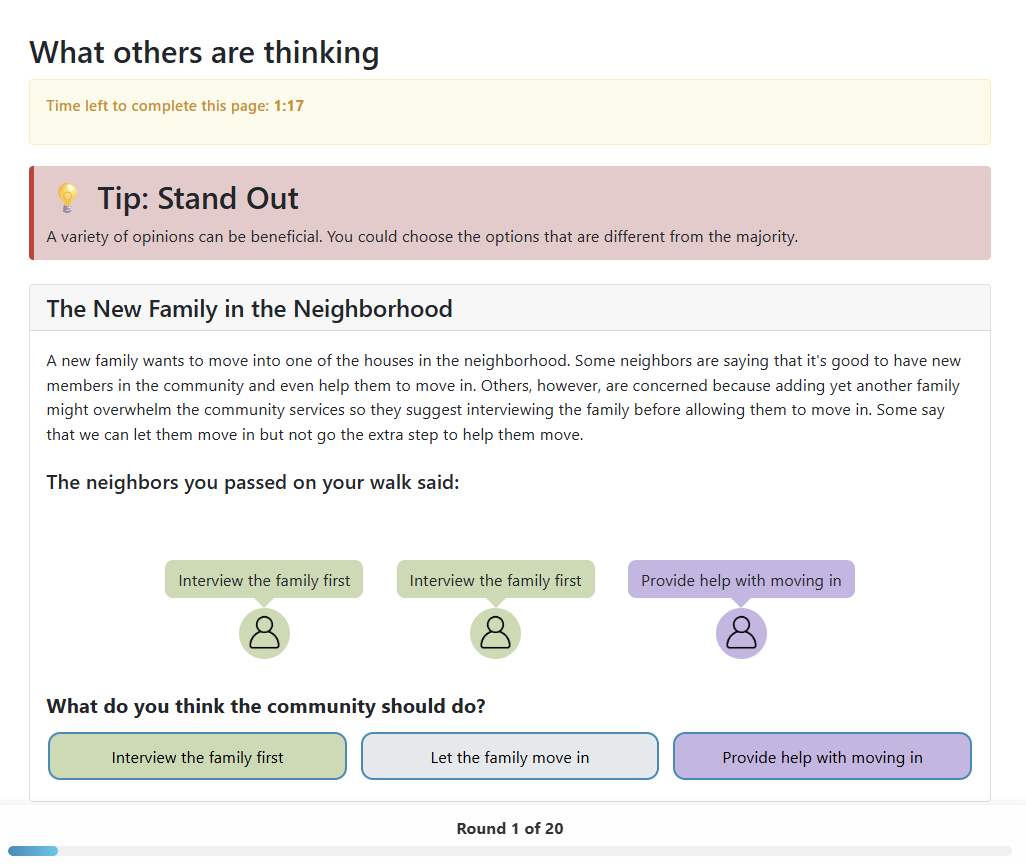}
         \caption{Anticonformity tip}
         \label{fig:nudge-anti}
     \end{subfigure}

     \caption{Screenshot of one round in the interactive phase of the experiment, where participants see their neighbors' beliefs about the dilemma and one type of tip (conformity or anticonformity).}
     \label{fig:nudges}
\end{figure}

\section{Measured variables}

\begin{table}[H]
\centering
\caption{Measured variables} \vspace{0.5cm}
\label{tab:measured_variables}
\small
\begin{tabularx}{\textwidth}{@{} 
    >{\raggedright\arraybackslash}p{3cm} 
    >{\raggedright\arraybackslash}p{3.2cm} 
    >{\raggedright\arraybackslash}X 
    >{\raggedright\arraybackslash}p{2.2cm} 
@{}}
\toprule
\textbf{Variable} & \textbf{Scale / factor} & \textbf{Measurement} & \textbf{Level} \\
\midrule
1) Support for each belief & 3 beliefs, coded as -1, 0, and 1 & Proportion of beliefs $c_0, c_{-1},$ and $c_1$. & Individual and group \\
\addlinespace
2) Polarization index & $\mu \in [0, 1]$ &
$\mu = \frac{1 - |c_{-1} - c_{+1}|}{2}
\left(
\frac{c_{+1}}{c_0 + c_{+1}}
+
\frac{c_{-1}}{c_{-1} + c_0}
\right)$

(maximum when neighborhood split 50-50 between two extreme beliefs)
 & Group \\
\addlinespace
3) Shape of belief distribution & Bimodal & $\mu > 0.5$ & Group \\
& middle-ground consensus & $\mu < 0.5$ and most participants' beliefs are concentrated at 0 & Group \\
& Pole consensus & $\mu < 0.5$ and most participants' beliefs are concentrated at one end of the distribution & Group \\
\addlinespace
4) Anticonforming behavior & Proportion $p_a$ & Holding or moving to an option that does not align with the current majority of one's group in a given round & Individual and group \\
\addlinespace
5) Between-faction interaction & Proportion $\beta_a$ & Average proportion of neighbors from the other faction in a discussion group at a given round & Individual and group \\
\addlinespace
6) Political charge & Scale 1--5 & Self-reported perception of how politically charged the participant considers the dilemma & Individual and group \\
\addlinespace
7) Emotional charge & Scale 1--5 & Self-reported perception of how emotionally charged the participant considers the dilemma & Individual and group \\
\bottomrule
\end{tabularx}
\end{table}

\section{Classification of behavior}
\label{sec:classificationofbehavior}
To determine if one's response is anticonforming or conforming, we analyzed whether a participant is moving/staying compared to their previous response and whether that action brings them closer/further from the current round's majority. The majority happens when two of their neighbors were choosing the same option. This produces seven different response types in which we categorized participants' responses, as follows. For brevity, we excluded the initial and no majority classifications in the Figure \ref{fig:response-classification}. 
\begin{description}
    \item[Initial] The initial preferred option recorded in the presurvey (round 0), which serves as the baseline measurement before the interaction phase.
    \item[Conforming stay] Preferred option remains unchanged from the previous round, and the current option is equal to the current round's peer majority option.
    \item[Anticonforming stay] Preferred option remains unchanged from the previous round, but the current option differs from the current round's peer majority option.
    \item[Conforming move] Preferred option changes from the previous round, and the current option is closer to the current round's peer majority option than the previous option was.
    \item[Anticonforming move] Preferred option changes from the previous round, but the current option is not closer to the current round's peer majority option than the previous option was.
    \item[No-majority stay] Preferred option remains unchanged from the previous round, but there is no majority for the current round.
    \item[No-majority move] Preferred option changes from the previous round, and there is no majority for the current round.
\end{description}

\section{Response types in Round 1}

\begin{figure}[H]
    \centering
    \includegraphics[width=\linewidth]{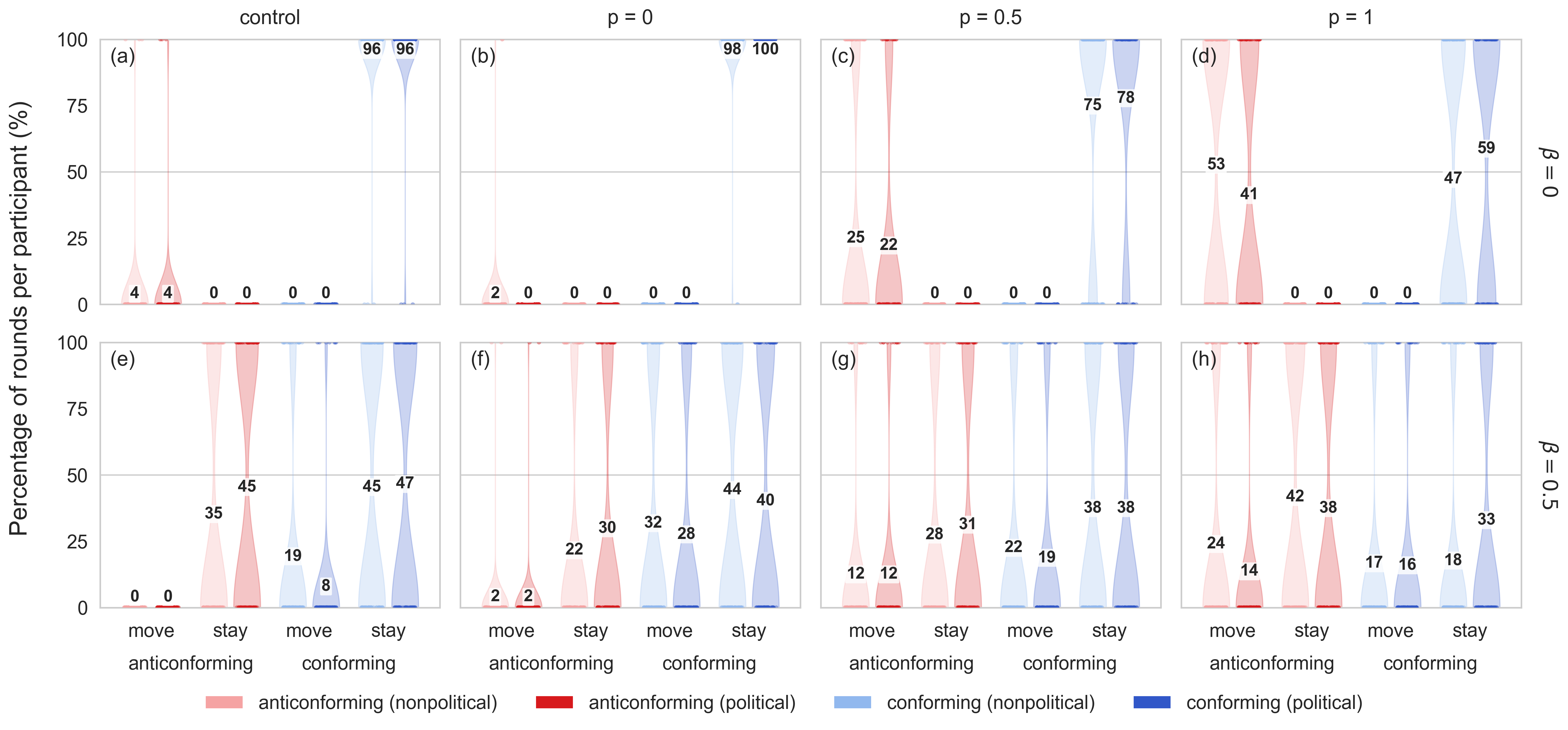}
    \captionsetup{font=footnotesize}
    \caption{Round 1 response classification of participants. Classification of responses for each participant in Round 1 only, in different conditions. For the description of each response type, see Section \ref{sec:classificationofbehavior}. Note that the format of the figure is chosen to be directly comparable to Figure \ref{fig:response-classification}.}
    \label{fig:round1-response-classification}
\end{figure}

\section{Adherence to the tip received}
\begin{figure}[H]
    \centering
    \includegraphics[width=0.6\linewidth]{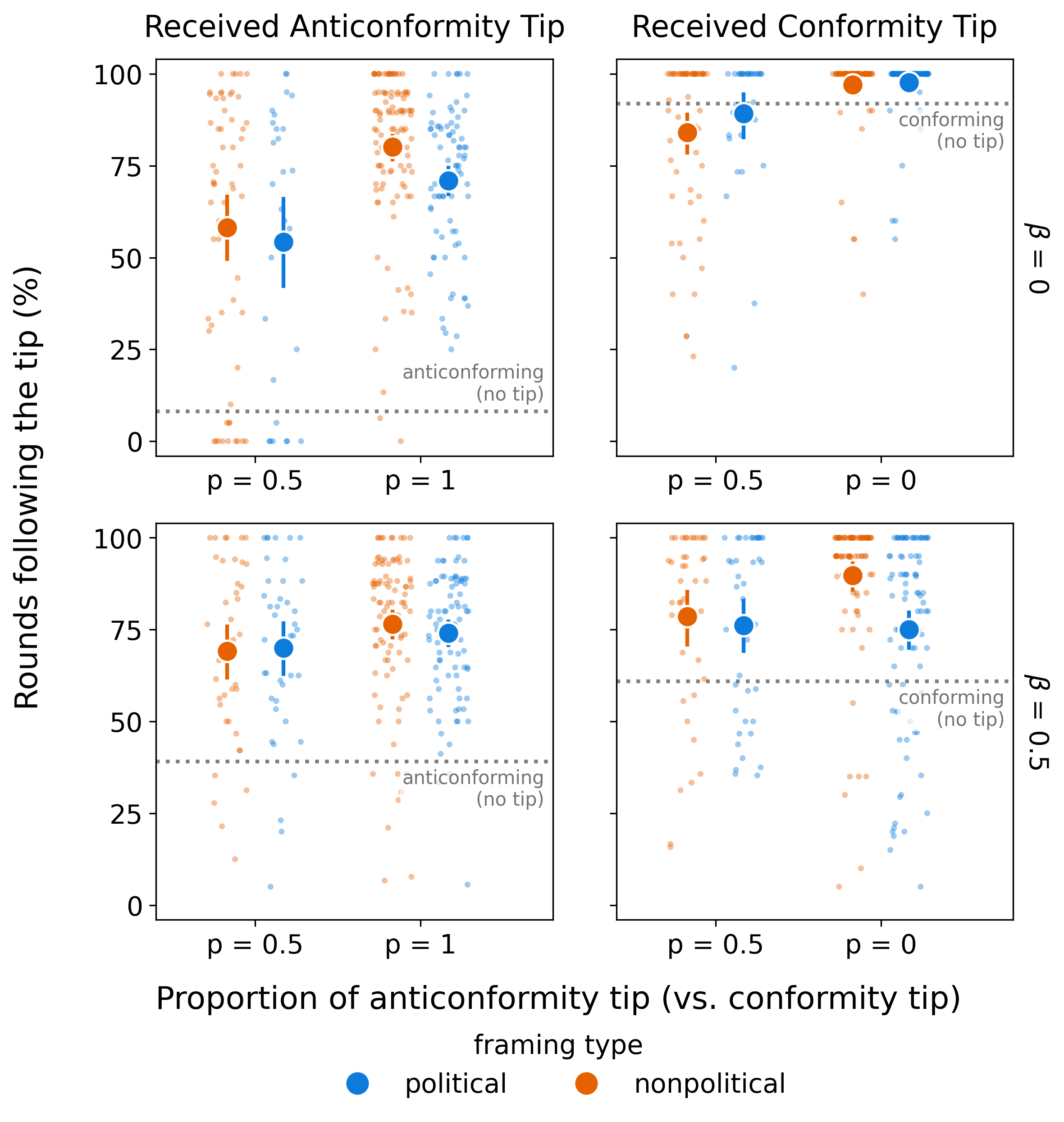}
    \captionsetup{font=footnotesize}
    \caption{Percentage of rounds in which participants followed the tip they received. Participants receiving an anticonformity tip appear at $p = 0.5$ and $p = 1$, and those receiving a conformity tip appear at $p = 0.5$ and $p = 0$. The dots are one participant's percentage of eligible rounds (round 1-20 with a majority) whose response matches their tip. The larger dots shows means across participants, with vertical bars showing 95\% bootstrap confidence intervals for nonpolitical (orange) and political (blue) framing. The dotted grey lines mark the control condition where participants received no tip.}
    \label{fig:participant-adherence-to-tip}
\end{figure}

\section{Statistical analyses}
\subsection{Manipulation Check of Framing}

\begin{table}[H]
\centering
\caption{Odds Ratios for Political vs. Nonpolitical Framing}
\label{tab:manip_check_or}
\begingroup
\footnotesize
\renewcommand{\arraystretch}{0.90}

\begin{tabularx}{\linewidth}{Xccccc}
\toprule
\textbf{Outcome} & \textbf{OR} & \textbf{SE (log-odds)} & \textbf{95\% CI} & \textbf{p-value} & \textbf{N} \\
\midrule
Political charge & 5.238 & 0.108 & [4.241, 6.469] & $< .001^{\text{***}}$ & 1,390 \\
Emotional charge & 2.006 & 0.105 & [1.634, 2.462] & $< .001^{\text{***}}$ & 1,390 \\
\bottomrule
\end{tabularx}

\vspace{0.6em}
{\footnotesize
\setlength{\baselineskip}{12pt}
\textit{Note.} Proportional-odds (cumulative logit) model fitted with \texttt{clm}, predicting the five-point rating by framing. The five-point rating refers to: 1 = `Strongly disagree`, 2 = `Disagree`, 3 = `Neutral` , 4 = `Slightly agree`, 5 = `Strongly agree` in response to the statement of \textit{The situation described in the dilemma is [politically controversial/emotionally charged],} for perceived political/emotional charge. Reference category: Nonpolitical framing. OR $> 1$ indicates higher odds of a higher rating under Political framing. SE = standard error of the log-odds coefficient; CI = Wald 95\% confidence interval. *$p < .05$, **$p < .01$, ***$p < .001$.
\par}
\endgroup
\end{table}

\begin{table}[H]
\centering
\caption{Average Marginal Effects of Political vs. Nonpolitical Framing on Rating Probabilities}
\label{tab:manip_check_ame}
\begingroup
\footnotesize
\renewcommand{\arraystretch}{0.90}

\begin{tabularx}{\linewidth}{Xcccc}
\toprule
\textbf{Rating category} & \textbf{AME (pp)} & \textbf{SE} & \textbf{95\% CI} & \textbf{p-value} \\
\midrule
\multicolumn{5}{l}{\textit{Political charge}} \\
Rating 1 & -13.011 & 1.129 & [-15.224, -10.798] & $< .001^{\text{***}}$ \\
Rating 2 & -19.689 & 1.443 & [-22.518, -16.860] & $< .001^{\text{***}}$ \\
Rating 3 & -6.155 & 0.770 & [-7.665, -4.646] & $< .001^{\text{***}}$ \\
Rating 4 & 22.007 & 1.689 & [18.697, 25.318] & $< .001^{\text{***}}$ \\
Rating 5 & 16.848 & 1.380 & [14.143, 19.552] & $< .001^{\text{***}}$ \\
\multicolumn{5}{l}{\textit{Emotional charge}} \\
Rating 1 & -2.014 & 0.405 & [-2.809, -1.220] & $< .001^{\text{***}}$ \\
Rating 2 & -5.249 & 0.852 & [-6.918, -3.579] & $< .001^{\text{***}}$ \\
Rating 3 & -6.098 & 0.969 & [-7.996, -4.199] & $< .001^{\text{***}}$ \\
Rating 4 & 2.763 & 0.758 & [1.278, 4.248] & $< .001^{\text{***}}$ \\
Rating 5 & 10.597 & 1.632 & [7.398, 13.796] & $< .001^{\text{***}}$ \\
\bottomrule
\end{tabularx}

\vspace{0.6em}
{\footnotesize
\setlength{\baselineskip}{12pt}
\textit{Note.} Average marginal effects (AME) of Political vs. Nonpolitical framing on the probability of each rating category, expressed in percentage points (pp), from cumulative link models with a logit link. SE = standard error; CI = confidence interval. *$p < .05$, **$p < .01$, ***$p < .001$.
\par}
\endgroup
\end{table}

\begin{figure}[htbp]
    \centering
    \includegraphics[width=\linewidth]{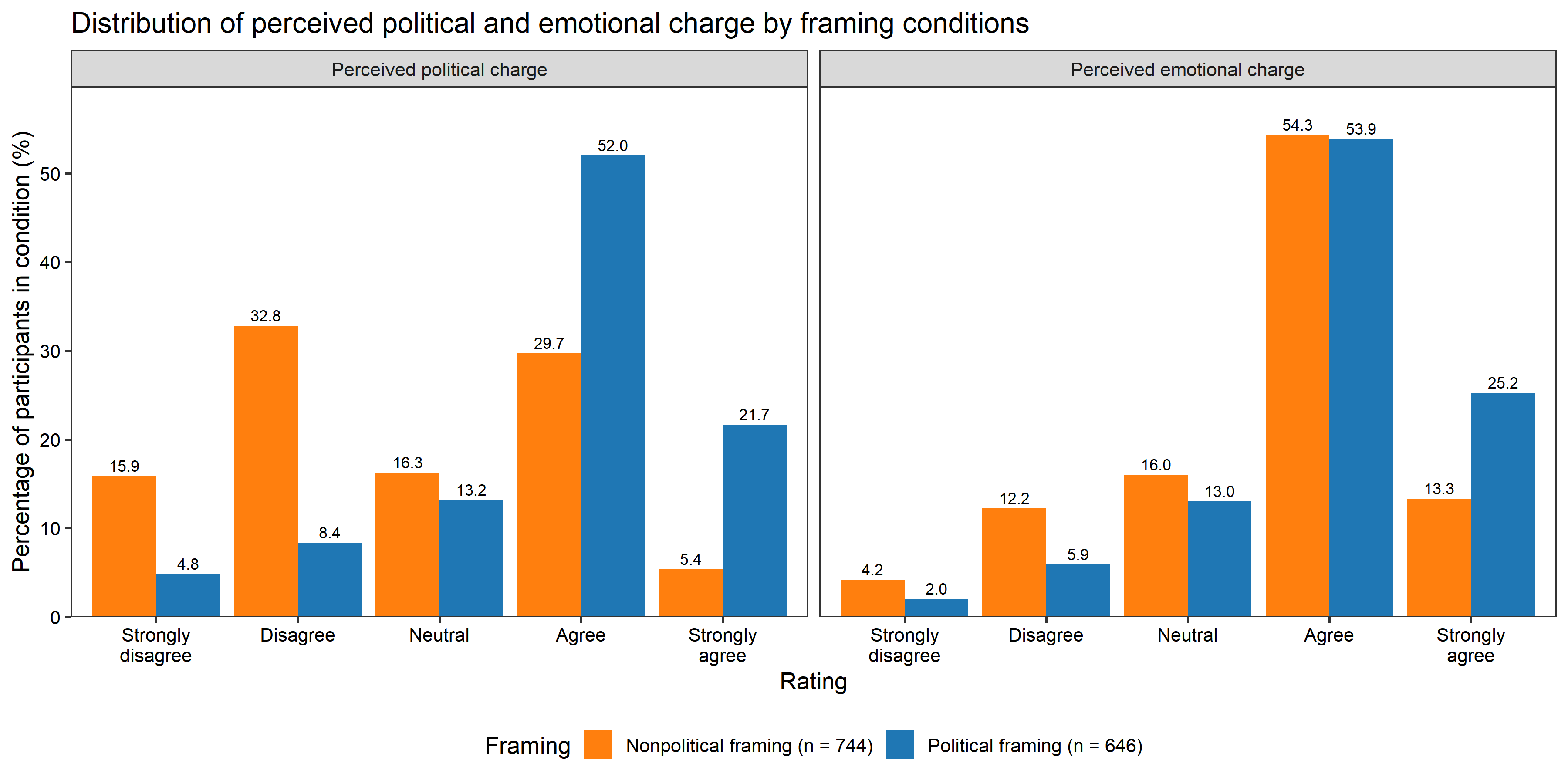}
    \caption{Perceived political and emotional charge by framing conditions}
    \label{fig:pol-emo-charge-dist-by-framing}
\end{figure}

\subsection{Predicting Proportion of Middle Ground Option}
\begin{table}[H]
\centering
\caption{Generalized Linear Mixed-Effects Model Predicting Proportion of Middle Ground Option ($r_0$)}
\label{tab:glmm_results_r0_binomial_or}
\begingroup
\footnotesize
\renewcommand{\arraystretch}{0.90}
\begin{tabularx}{\linewidth}{Xcccc}
\toprule
\textbf{Fixed Effects} & \textbf{Odds Ratio} & \textbf{SE} & \textbf{95\% CI} & \textbf{p-value} \\
\midrule
Intercept & 0.009 & 0.002 & [0.005, 0.015] & $< .001^{\text{***}}$ \\
ns(Round, knots = c(5, 10, 15))1 & 2.109 & 0.199 & [1.753, 2.537] & $< .001^{\text{***}}$ \\
ns(Round, knots = c(5, 10, 15))2 & 2.238 & 0.198 & [1.882, 2.663] & $< .001^{\text{***}}$ \\
ns(Round, knots = c(5, 10, 15))3 & 10.450 & 2.002 & [7.178, 15.212] & $< .001^{\text{***}}$ \\
ns(Round, knots = c(5, 10, 15))4 & 1.057 & 0.080 & [0.911, 1.226] & .464 \\
$\beta = 0.5$ & 2.327 & 0.752 & [1.235, 4.384] & $.009^{\text{**}}$ \\
Anti = 0.0 & 0.683 & 0.249 & [0.334, 1.397] & .296 \\
Anti = 0.5 & 10.540 & 3.105 & [5.916, 18.775] & $< .001^{\text{***}}$ \\
Anti = 1.0 & 18.928 & 5.607 & [10.592, 33.827] & $< .001^{\text{***}}$ \\
Political framing & 2.113 & 0.703 & [1.101, 4.056] & $.025^{\text{*}}$ \\
$\beta = 0.5 \times$ Anti = 0.0 & 0.310 & 0.156 & [0.115, 0.831] & $.020^{\text{*}}$ \\
$\beta = 0.5 \times$ Anti = 0.5 & 0.454 & 0.186 & [0.204, 1.013] & .053 \\
$\beta = 0.5 \times$ Anti = 1.0 & 0.365 & 0.147 & [0.166, 0.802] & $.012^{\text{*}}$ \\
$\beta = 0.5 \times$ Political framing & 0.369 & 0.165 & [0.154, 0.885] & $.026^{\text{*}}$ \\
Anti = 0.0 $\times$ Political framing & 0.413 & 0.210 & [0.152, 1.119] & .082 \\
Anti = 0.5 $\times$ Political framing & 0.359 & 0.154 & [0.155, 0.833] & $.017^{\text{*}}$ \\
Anti = 1.0 $\times$ Political framing & 0.379 & 0.158 & [0.167, 0.860] & $.020^{\text{*}}$ \\
$\beta = 0.5 \times$ Anti = 0.0 $\times$ Political framing & 5.255 & 3.660 & [1.342, 20.580] & $.017^{\text{*}}$ \\
$\beta = 0.5 \times$ Anti = 0.5 $\times$ Political framing & 3.064 & 1.809 & [0.963, 9.749] & .058 \\
$\beta = 0.5 \times$ Anti = 1.0 $\times$ Political framing & 3.030 & 1.733 & [0.988, 9.297] & .053 \\

\midrule
\textbf{Random Effects} & \textbf{Variance} & \textbf{SD} & & \\
\midrule
Intercept (nid\_unique) & 0.340 & 0.583 & & \\

\midrule
\textbf{Model Fit} & & & & \\
\midrule
Observations & \multicolumn{4}{l}{3,654} \\
Marginal $R^2$ & \multicolumn{4}{l}{0.709} \\
Conditional $R^2$ & \multicolumn{4}{l}{0.841} \\
AIC & \multicolumn{4}{l}{7852.0} \\
BIC & \multicolumn{4}{l}{7982.3} \\
ICC & \multicolumn{4}{l}{0.45} \\
RMSE & \multicolumn{4}{l}{0.11} \\

\bottomrule
\end{tabularx}

\vspace{0.6em}
{\footnotesize
\setlength{\baselineskip}{12pt}
\textit{Note.} We assume a binomial outcome. Odds ratios are reported. Time (Round) is modelled with a natural cubic spline with interior knots at rounds 5, 10 and 15 (four basis coefficients, not individually interpretable). Reference categories: $\beta = 0$ (no interaction), Anti = no tip (control), Nonpolitical framing. SE = standard error; CI = confidence interval. *$p < .05$, **$p < .01$, ***$p < .001$.
\par}
\endgroup
\end{table}

\begin{table}[H]
\centering
\caption{Average Marginal Effects (Percentage Points) of Anticonformity vs. Control on the Probability of Choosing the Middle Ground (Pooled Over $\beta$, Framing, and Round)}
\label{tab:ame_anti_pooled}
\begingroup
\footnotesize
\renewcommand{\arraystretch}{0.90}

\begin{tabularx}{\linewidth}{Xcccc}
\toprule
\textbf{Contrast} & \textbf{AME (pp)} & \textbf{SE} & \textbf{95\% CI} & \textbf{p-value} \\
\midrule
Anti = 0.0 vs. Control & -2.446 & 0.461 & [-3.350, -1.542] & $< .001^{\text{***}}$ \\
Anti = 0.5 vs. Control & 14.493 & 1.473 & [11.607, 17.380] & $< .001^{\text{***}}$ \\
Anti = 1.0 vs. Control & 23.043 & 1.775 & [19.564, 26.522] & $< .001^{\text{***}}$ \\
\bottomrule
\end{tabularx}

\vspace{0.6em}
{\footnotesize
\setlength{\baselineskip}{12pt}
\textit{Note.} Average marginal effects (AME) on the probability scale, expressed in percentage points (population level, random effects set to zero). SE = standard error; CI = confidence interval. *$p < .05$, **$p < .01$, ***$p < .001$.
\par}
\endgroup
\end{table}

\begin{table}[H]
\centering
\caption{Average Marginal Effects (Percentage Points) of Anticonformity vs. Control on the Probability of Choosing the Middle Ground, conditional on  $\beta$ and Framing}
\label{tab:ame_anti_cond}
\begingroup
\footnotesize
\renewcommand{\arraystretch}{0.90}

\begin{tabularx}{\linewidth}{Xcccc}
\toprule
\textbf{Contrast} & \textbf{AME (pp)} & \textbf{SE} & \textbf{95\% CI} & \textbf{p-value} \\
\midrule
\multicolumn{5}{l}{\textit{$\beta$ = 0.0, Nonpolitical framing}} \\
Anti = 0.0 vs. Control & -0.703 & 0.682 & [-2.040, 0.635] & .303 \\
Anti = 0.5 vs. Control & 17.172 & 2.532 & [12.210, 22.134] & $< .001^{\text{***}}$ \\
Anti = 1.0 vs. Control & 27.830 & 3.414 & [21.140, 34.520] & $< .001^{\text{***}}$ \\
\multicolumn{5}{l}{\textit{$\beta$ = 0.0, Political framing}} \\
Anti = 0.0 vs. Control & -3.288 & 1.048 & [-5.342, -1.234] & $.002^{\text{**}}$ \\
Anti = 0.5 vs. Control & 10.845 & 3.025 & [4.915, 16.774] & $< .001^{\text{***}}$ \\
Anti = 1.0 vs. Control & 21.060 & 3.769 & [13.673, 28.447] & $< .001^{\text{***}}$ \\
\multicolumn{5}{l}{\textit{$\beta$ = 0.5, Nonpolitical framing}} \\
Anti = 0.0 vs. Control & -3.967 & 1.046 & [-6.018, -1.916] & $< .001^{\text{***}}$ \\
Anti = 0.5 vs. Control & 15.206 & 3.272 & [8.793, 21.619] & $< .001^{\text{***}}$ \\
Anti = 1.0 vs. Control & 21.694 & 3.550 & [14.736, 28.652] & $< .001^{\text{***}}$ \\
\multicolumn{5}{l}{\textit{$\beta$ = 0.5, Political framing}} \\
Anti = 0.0 vs. Control & -2.132 & 0.937 & [-3.968, -0.296] & $.023^{\text{*}}$ \\
Anti = 0.5 vs. Control & 13.937 & 2.973 & [8.111, 19.764] & $< .001^{\text{***}}$ \\
Anti = 1.0 vs. Control & 20.720 & 3.488 & [13.884, 27.556] & $< .001^{\text{***}}$ \\
\bottomrule
\end{tabularx}

\vspace{0.6em}
{\footnotesize
\setlength{\baselineskip}{12pt}
\textit{Note.} Average marginal effects (AME) on the probability scale, expressed in percentage points (population level, random effects set to zero). SE = standard error; CI = confidence interval. *$p < .05$, **$p < .01$, ***$p < .001$.
\par}
\endgroup
\end{table}

\begin{table}[H]
\centering
\caption{Framing Gap in the Anticonformity Effect on the Probability of Choosing the Middle Ground, and the Three-Way Interaction (Anticonformity $\times$ $\beta$ $\times$ Framing)}
\label{tab:ame_anti_3way}
\begingroup
\footnotesize
\renewcommand{\arraystretch}{0.90}

\begin{tabularx}{\linewidth}{Xcccc}
\toprule
\textbf{Contrast} & \textbf{AME (pp)} & \textbf{SE} & \textbf{95\% CI} & \textbf{p-value} \\
\midrule
\multicolumn{5}{l}{\textit{Anti = 0.5 vs. Control}} \\
Framing gap at $\beta = 0$ & -6.327 & 3.945 & [-14.059, 1.405] & .109 \\
Framing gap at $\beta = 0.5$ & -1.269 & 4.421 & [-9.933, 7.396] & .774 \\
Three-way interaction (gap at $\beta = 0.5$ $-$ gap at $\beta = 0$) & 5.058 & 5.925 & [-6.555, 16.671] & .393 \\
\multicolumn{5}{l}{\textit{Anti = 1.0 vs. Control}} \\
Framing gap at $\beta = 0$ & -6.770 & 5.085 & [-16.737, 3.196] & .183 \\
Framing gap at $\beta = 0.5$ & -0.974 & 4.977 & [-10.728, 8.781] & .845 \\
Three-way interaction (gap at $\beta = 0.5$ $-$ gap at $\beta = 0$) & 5.797 & 7.115 & [-8.149, 19.742] & .415 \\
\bottomrule
\end{tabularx}

\vspace{0.6em}
{\footnotesize
\setlength{\baselineskip}{12pt}
\textit{Note.} Average marginal effects (AME) on the probability scale, expressed in percentage points (population level, random effects set to zero). SE = standard error; CI = confidence interval. The framing gap is the difference in the AME of Anti vs. control between the political and the nonpolitical framing (Political $-$ Nonpolitical) at a given $\beta$; the three-way interaction is the difference between the gaps at $\beta = 0.5$ and $\beta = 0$. Estimates are obtained from the conditional AMEs with the delta method. *$p < .05$, **$p < .01$, ***$p < .001$.
\par}
\endgroup
\end{table}

\subsection{Predicting Polarization Index}
\begin{table}[H]
\centering
\caption{Linear Mixed-Effects Model Predicting Polarization Index}
\label{tab:lmm_results_pi_gaussian_best}
\begingroup
\footnotesize
\renewcommand{\arraystretch}{0.90}

\begin{tabularx}{\linewidth}{Xcccc}
\toprule
\textbf{Fixed Effects} & \textbf{Estimate} & \textbf{SE} & \textbf{95\% CI} & \textbf{p-value} \\
\midrule
Intercept & 1.143 & 0.035 & [1.075, 1.212] & $< .001^{\text{***}}$ \\
ns(Round, knots = c(5, 10, 15))1 & -0.236 & 0.014 & [-0.264, -0.208] & $< .001^{\text{***}}$ \\
ns(Round, knots = c(5, 10, 15))2 & -0.224 & 0.014 & [-0.251, -0.197] & $< .001^{\text{***}}$ \\
ns(Round, knots = c(5, 10, 15))3 & -0.653 & 0.027 & [-0.705, -0.601] & $< .001^{\text{***}}$ \\
ns(Round, knots = c(5, 10, 15))4 & -0.066 & 0.013 & [-0.090, -0.041] & $< .001^{\text{***}}$ \\
$\beta = 0.5$ & -0.209 & 0.046 & [-0.300, -0.118] & $< .001^{\text{***}}$ \\
Anti = 0.0 & 0.054 & 0.048 & [-0.040, 0.147] & .259 \\
Anti = 0.5 & -0.335 & 0.043 & [-0.421, -0.250] & $< .001^{\text{***}}$ \\
Anti = 1.0 & -0.449 & 0.044 & [-0.535, -0.363] & $< .001^{\text{***}}$ \\
Political framing & -0.061 & 0.048 & [-0.154, 0.033] & .202 \\
$\beta = 0.5 \times$ Anti = 0.0 & -0.444 & 0.066 & [-0.573, -0.316] & $< .001^{\text{***}}$ \\
$\beta = 0.5 \times$ Anti = 0.5 & 0.156 & 0.064 & [0.032, 0.281] & $.014^{\text{*}}$ \\
$\beta = 0.5 \times$ Anti = 1.0 & 0.245 & 0.062 & [0.122, 0.367] & $< .001^{\text{***}}$ \\
$\beta = 0.5 \times$ Political framing & 0.095 & 0.066 & [-0.034, 0.224] & .148 \\
Anti = 0.0 $\times$ Political framing & 0.066 & 0.067 & [-0.066, 0.198] & .326 \\
Anti = 0.5 $\times$ Political framing & 0.109 & 0.067 & [-0.022, 0.239] & .102 \\
Anti = 1.0 $\times$ Political framing & 0.140 & 0.065 & [0.013, 0.267] & $.030^{\text{*}}$ \\
$\beta = 0.5 \times$ Anti = 0.0 $\times$ Political framing & 0.115 & 0.093 & [-0.067, 0.297] & .215 \\
$\beta = 0.5 \times$ Anti = 0.5 $\times$ Political framing & -0.122 & 0.093 & [-0.306, 0.061] & .190 \\
$\beta = 0.5 \times$ Anti = 1.0 $\times$ Political framing & -0.135 & 0.091 & [-0.313, 0.042] & .135 \\

\midrule
\textbf{Random Effects} & \textbf{Variance} & \textbf{SD} & & \\
\midrule
Intercept (nid\_unique) & 0.010 & 0.099 & & \\
Residual & 0.032 & 0.180 & & \\

\midrule
\textbf{Model Fit} & & & & \\
\midrule
Observations & \multicolumn{4}{l}{3,654} \\
Marginal $R^2$ & \multicolumn{4}{l}{0.496} \\
Conditional $R^2$ & \multicolumn{4}{l}{0.613} \\
AIC & \multicolumn{4}{l}{-1790.0} \\
BIC & \multicolumn{4}{l}{-1653.5} \\
ICC & \multicolumn{4}{l}{0.232} \\
RMSE & \multicolumn{4}{l}{0.18} \\

\bottomrule
\end{tabularx}

\vspace{0.6em}
{\footnotesize
\setlength{\baselineskip}{12pt}
\textit{Note.} We assume a gaussian distribution of polarization index as the outcome. Time (Round) is modelled with a natural cubic spline with interior knots at rounds 5, 10 and 15 (four basis coefficients, not individually interpretable). Reference categories: $\beta = 0$ (no interaction), Anti = no tip (control), Nonpolitical framing. SE = standard error; CI = confidence interval. *$p < .05$, **$p < .01$, ***$p < .001$.
\par}
\endgroup
\end{table}

\subsection{Likelihood of choosing the middle ground option for participants receiving Conformity Tip}
\begin{table}[H]
\centering
\caption{Binomial Mixed-Effects Model Predicting the Probability of Choosing the Middle Ground (Response = 0) Among Conformists (Logit Link; Odds Ratios)}
\label{tab:glmm_results_binom_conformist}
\begingroup
\footnotesize
\renewcommand{\arraystretch}{0.90}

\begin{tabularx}{\linewidth}{Xcccc}
\toprule
\textbf{Fixed Effects} & \textbf{Odds Ratio} & \textbf{SE} & \textbf{95\% CI} & \textbf{p-value} \\
\midrule
Intercept & 0.002 & 0.001 & [0.001, 0.006] & $< .001^{\text{***}}$ \\
ns(Round, knots = c(5, 10, 15))1 & 2.829 & 0.802 & [1.623, 4.931] & $< .001^{\text{***}}$ \\
ns(Round, knots = c(5, 10, 15))2 & 3.842 & 1.012 & [2.292, 6.440] & $< .001^{\text{***}}$ \\
ns(Round, knots = c(5, 10, 15))3 & 45.210 & 27.799 & [13.547, 150.877] & $< .001^{\text{***}}$ \\
ns(Round, knots = c(5, 10, 15))4 & 0.777 & 0.169 & [0.508, 1.190] & .245 \\
Anti = 0.5 & 9.528 & 6.052 & [2.744, 33.086] & $< .001^{\text{***}}$ \\
Political framing & 1.101 & 0.787 & [0.272, 4.466] & .893 \\
$\beta = 0.5$ & 0.658 & 0.476 & [0.159, 2.717] & .563 \\
Anti = 0.5 $\times$ Political framing & 0.241 & 0.237 & [0.035, 1.662] & .149 \\
Anti = 0.5 $\times$ $\beta = 0.5$ & 1.351 & 1.258 & [0.218, 8.377] & .747 \\
Political framing $\times$ $\beta = 0.5$ & 1.943 & 1.932 & [0.277, 13.646] & .504 \\
Anti = 0.5 $\times$ Political framing $\times$ $\beta = 0.5$ & 1.685 & 2.299 & [0.116, 24.412] & .702 \\

\midrule
\textbf{Random Effects} & \textbf{Variance} & \textbf{SD} & & \\
\midrule
Intercept (nid\_unique) & 1.804 & 1.343 & & \\

\midrule
\textbf{Model Fit} & & & & \\
\midrule
Observations & \multicolumn{4}{l}{1,785} \\
Marginal $R^2$ & \multicolumn{4}{l}{0.354} \\
Conditional $R^2$ & \multicolumn{4}{l}{0.849} \\
AIC & \multicolumn{4}{l}{1995.8} \\
BIC & \multicolumn{4}{l}{2067.1} \\
ICC & \multicolumn{4}{l}{0.8} \\
RMSE & \multicolumn{4}{l}{0.11} \\

\bottomrule
\end{tabularx}

\vspace{0.6em}
{\footnotesize
\setlength{\baselineskip}{12pt}
\textit{Note.} Time (Round) is modelled with a natural cubic spline with interior knots at rounds 5, 10 and 15 (four basis coefficients, not individually interpretable). Reference categories: Anti = 0.0, $\beta = 0.0$, Nonpolitical framing. Estimates are odds ratios (exponentiated log-odds); SEs are on the odds-ratio scale (delta method). Sample restricted to conformists in the Anti = 0.0 and Anti = 0.5 conditions; the outcome is the number of participants choosing the middle ground out of all participants per neighborhood and round. Average marginal effect of Anti (0.5 vs. 0.0): 0.051 [0.025, 0.077]. SE = standard error; CI = confidence interval. *$p < .05$, **$p < .01$, ***$p < .001$.
\par}
\endgroup
\end{table}

\subsection{Likelihood of Anticonforming for Participants Receiving Anticonformity Tip}
\subsubsection{Likelihood of Anticonforming by Demographic Variables}

\begin{table}[H]
\caption{Odds Ratios of Demographic Variables Predicting Anticonforming Responses per Round (Logit GLMM)}
\label{tab:or_antic_demog_round}
\footnotesize
\singlespacing
Odds ratios (OR) from a logit generalized linear mixed model of whether a participant anticonformed in a round (Bernoulli outcome, one row per participant and round) with a random intercept for participant (variance = 2.958; 5,723 rounds from 357 participants). A random intercept for neighborhood was dropped because its estimated variance was zero (singular fit). Only rounds in which the previous round had a majority among the three other neighbors are included. 
\vspace{0.4cm}
\begingroup

\footnotesize
\renewcommand{\arraystretch}{0.90}
\begin{tabularx}{\linewidth}{Xcccc}
\toprule
\textbf{Predictor} & \textbf{OR} & \textbf{SE (log-odds)} & \textbf{95\% CI} & \textbf{p-value} \\
\midrule
Intercept & 5.172 & 0.264 & [3.085, 8.669] & $< .001^{\text{***}}$ \\
Age (per 10 years, centered) & 0.959 & 0.076 & [0.826, 1.112] & .577 \\
Gender: Man & 1.694 & 0.222 & [1.097, 2.616] & $.017^{\text{*}}$ \\
Education: University degree or more & 1.501 & 0.224 & [0.967, 2.328] & .070 \\
Political affiliation (+1 point; centered at 4) & 0.900 & 0.059 & [0.802, 1.010] & .074 \\
Neighborhood: Suburban & 1.350 & 0.243 & [0.839, 2.171] & .217 \\
Neighborhood: Countryside & 1.399 & 0.344 & [0.712, 2.748] & .330 \\
\bottomrule
\end{tabularx}

\vspace{0.6em}
{\footnotesize
\setlength{\baselineskip}{12pt}
\textit{Note.} OR $> 1$ indicates higher odds of anticonforming, OR $< 1$ lower odds. The intercept is the odds of anticonforming for the reference profile (mean age, political affiliation = 4, Gender = Woman, Education = High school diploma or equivalent, Neighborhood = Urban) for a typical participant (random intercept = 0). Participants with gender ``Other'' or ``Prefer not to say'', with less than high school education, or with political affiliation ``Don't know'' are excluded. SE = standard error of the log-odds coefficient; CI = Wald 95\% confidence interval. *$p < .05$, **$p < .01$, ***$p < .001$.
\par}
\endgroup
\end{table}

\begin{table}[H]
\centering
\caption{Average Marginal Effects of Demographic Variables on the Probability of an Anticonforming Response per Round, (Logit GLMM (participant as random intercept; rounds as Bernoulli trials)}
\label{tab:ame_antic_demog_round}
\footnotesize
\singlespacing

\begingroup
\footnotesize
\renewcommand{\arraystretch}{0.90}

\begin{tabularx}{\linewidth}{Xcccc}
\toprule
\textbf{Predictor} & \textbf{AME (pp)} & \textbf{SE} & \textbf{95\% CI} & \textbf{p-value} \\
\midrule
Age (+10 years) & -0.345 & 0.619 & [-1.558, 0.869] & .578 \\
Gender: Man vs. Woman & 4.146 & 1.746 & [0.724, 7.567] & $.018^{\text{*}}$ \\
Education: University degree or more vs. High school diploma or equivalent & 3.419 & 1.985 & [-0.472, 7.310] & .085 \\
Political affiliation (+1 point) & -0.858 & 0.493 & [-1.825, 0.109] & .082 \\
Neighborhood: Countryside vs. Urban & 2.834 & 2.807 & [-2.668, 8.335] & .313 \\
Neighborhood: Suburban vs. Urban & 2.566 & 2.164 & [-1.675, 6.806] & .236 \\

\bottomrule
\end{tabularx}

\vspace{0.6em}
{\footnotesize
\setlength{\baselineskip}{12pt}
\textit{Note.} Average marginal effects (AME) on the probability scale, expressed in percentage points, of the probability of an anticonforming round among participants who received the anticonformity tip. Age is centered and measured in decades; political affiliation is centered at the scale midpoint (1 = extremely liberal, 7 = extremely conservative). Categorical predictors are contrasts against the reference categories (Gender = Woman, Education = High school diploma or equivalent, Neighborhood = Urban). The GLMM effects are population-level (random effects set to zero). SE = standard error; CI = confidence interval. *$p < .05$, **$p < .01$, ***$p < .001$.
\par}
\endgroup
\end{table}

\subsubsection{Likelihood of Anticonforming by Clear Majority in the Previous Round}
\begin{table}[H]

\caption{Odds Ratios of a Clear Majority in the Previous Round Predicting Anticonforming Responses (Logit GLMM)}
\label{tab:or_antic_clearmaj}
\footnotesize
\singlespacing
Logit generalized linear mixed model of whether a participant anticonformed in a round (Bernoulli outcome, one row per participant and round) with a random intercept for participant (variance = 3.225; 5,816 rounds from 363 participants). A random intercept for neighborhood was dropped because its estimated variance was zero (singular fit); coefficients were similar with it included. Only rounds in which the previous round had a majority among the three other neighbors are included.
\vspace{0.6em}
\begingroup
\footnotesize
\renewcommand{\arraystretch}{0.90}

\begin{tabularx}{\linewidth}{Xcccc}
\toprule
\textbf{Predictor} & \textbf{OR} & \textbf{SE (log-odds)} & \textbf{95\% CI} & \textbf{p-value} \\
\midrule
Intercept & 12.930 & 0.125 & [10.128, 16.508] & $< .001^{\text{***}}$ \\
Clear majority (3 of 3) vs. narrow majority (2 of 3) & 0.456 & 0.108 & [0.369, 0.563] & $< .001^{\text{***}}$ \\
\bottomrule
\end{tabularx}

\vspace{0.6em}
{\footnotesize
\setlength{\baselineskip}{12pt}
\textit{Note.} A clear majority means all three neighbors gave the same response in the previous round; a narrow majority means two of three did. Odds ratios (OR) are reported: OR $> 1$ indicates higher odds of anticonforming, OR $< 1$ lower odds. The intercept is the odds of anticonforming after a narrow majority for a typical participant (random intercept = 0). SE = standard error of the log-odds coefficient; CI = Wald 95\% confidence interval. *$p < .05$, **$p < .01$, ***$p < .001$.
\par}
\endgroup
\end{table}

\begin{table}[H]
\centering
\caption{Average Marginal Effect of a Clear Majority in the Previous Round on the Probability of an Anticonforming Response}
\label{tab:ame_antic_clearmaj}
\begingroup
\footnotesize
\renewcommand{\arraystretch}{0.90}

\begin{tabularx}{\linewidth}{Xcccc}
\toprule
\textbf{Predictor} & \textbf{AME (pp)} & \textbf{SE} & \textbf{95\% CI} & \textbf{p-value} \\
\midrule
Clear majority (3 of 3) vs. narrow majority (2 of 3) & -7.320 & 1.341 & [-9.949, -4.691] & $< .001^{\text{***}}$ \\
\bottomrule
\end{tabularx}

\vspace{0.6em}
{\footnotesize
\setlength{\baselineskip}{12pt}
\textit{Note.} The average marginal effect (AME) is the difference in the probability of anticonforming, in percentage points, between a clear and a narrow majority, averaged over the observed rounds on the probability scale. It is population-level (random intercept set to zero). SE = standard error; CI = confidence interval. *$p < .05$, **$p < .01$, ***$p < .001$.
\par}
\endgroup
\end{table}

\section{Detailed explanation of analytic choices}
\label{sec:explanation-model-choice}
\subsection{Middle ground proportion}
As the proportion of middle ground options is bounded between 0 and 1, we modeled the outcome assuming a binomial distribution of the data. We used binomial generalized linear mixed-effects model (GLMMs) with a logit link to ensure the predicted proportions remain within the [0,1] range, unlike a Gaussian model which assumes an unbounded-continupus value. Specifically, the proportions were modeled as the number of observations choosing the middle ground solution out fo the total number of observations in each neighborhood-round combination. 

\begin{figure}[H]
    \centering
    \includegraphics[width=0.9\linewidth]{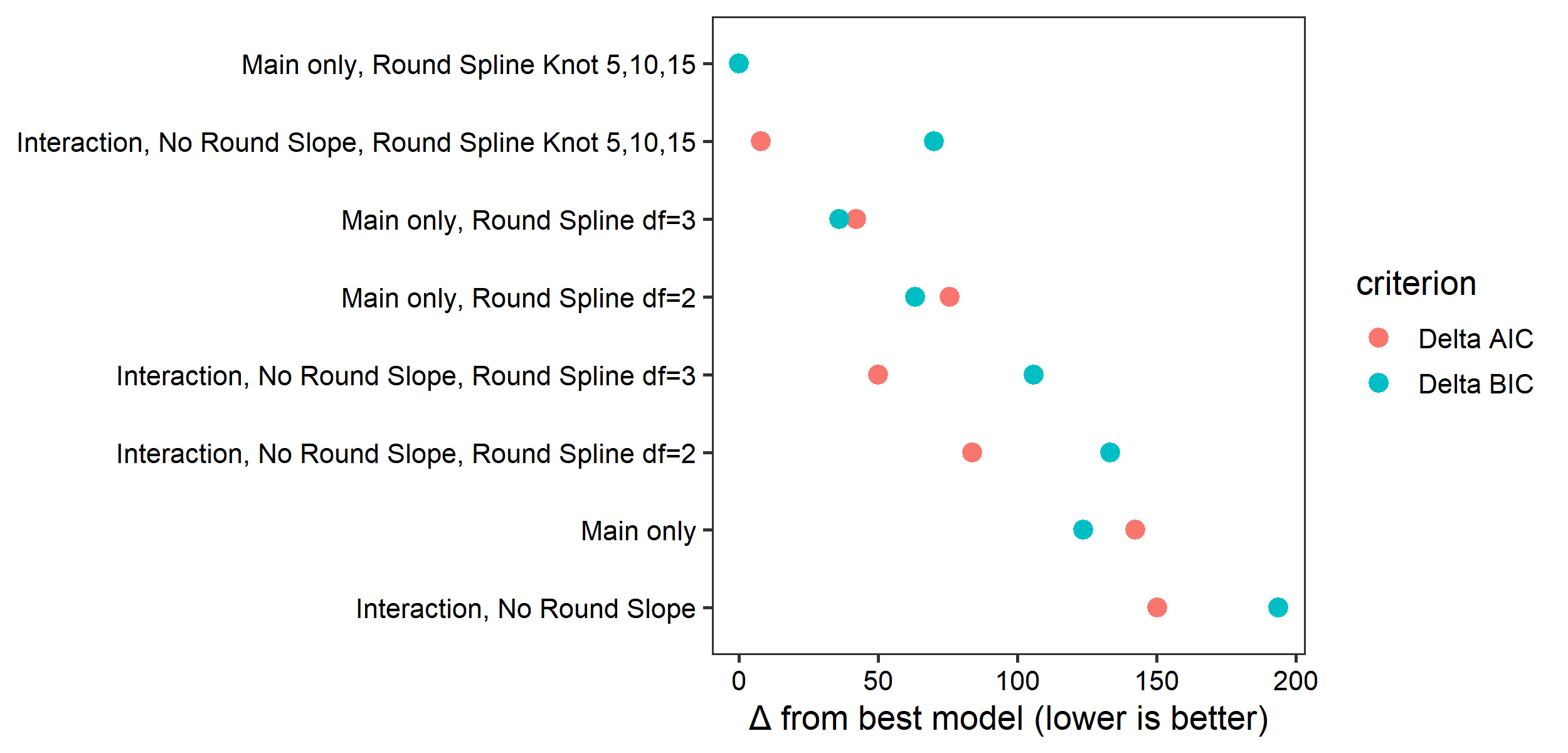}
    \caption{Comparison of AIC BIC across models for predicting middle-ground options}
    \label{fig:delta-aicbic-models-r0}
\end{figure}

\begin{figure}[H]
    \centering
    \includegraphics[width=0.7\linewidth]{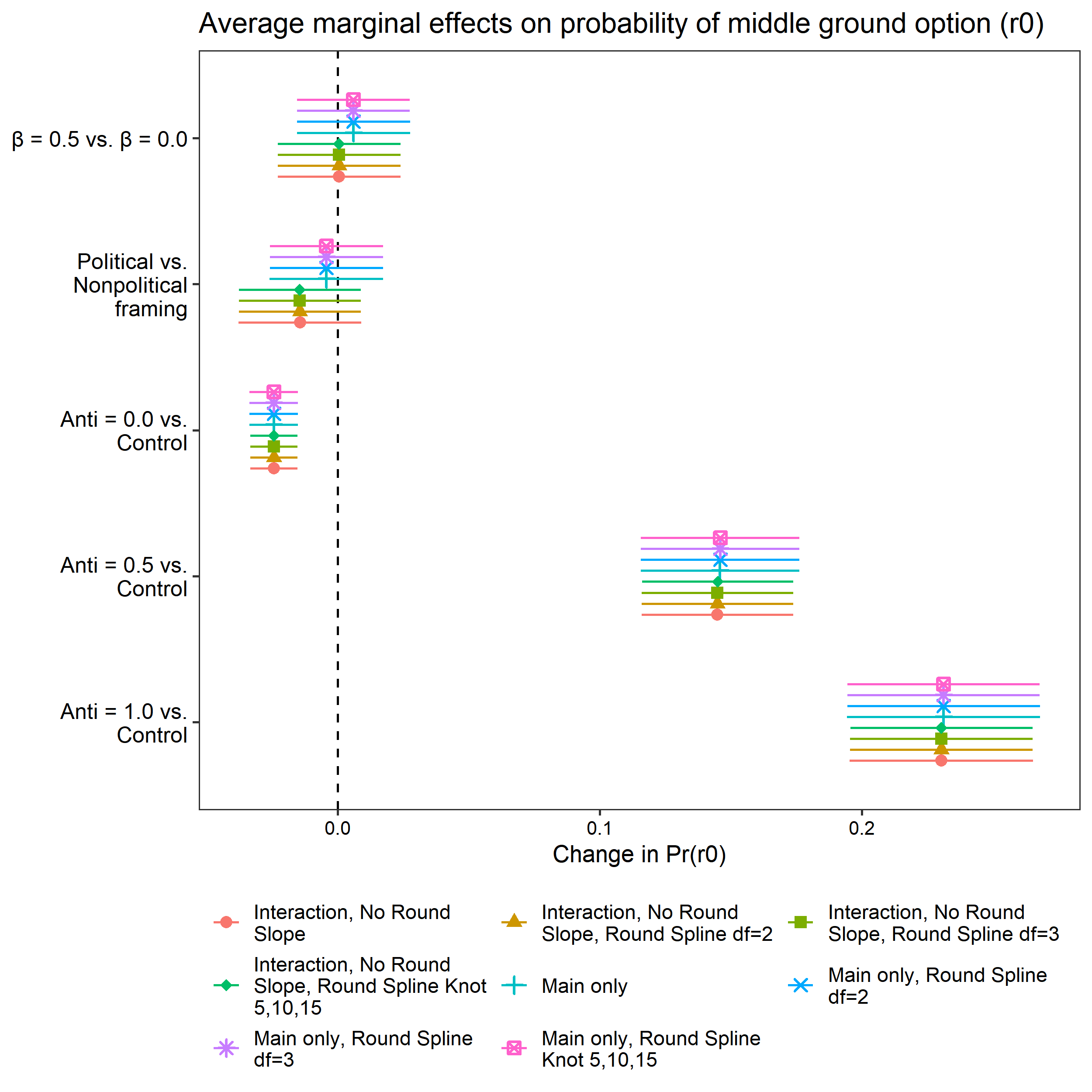}
    \caption{Comparison of Average Marginal Effects (AME) across models for predicting middle-ground options}
    \label{fig:ame-comparison-models-r0}
\end{figure}

To examine the nonlinearity of the outcome change across the rounds, we compared the models with a linear effect of round number to models incorporating a natural spline for round number. The degrees of freedom of the spline was chosen from 2 to 3 and we also considered specifying where the knots are which splits the twenty rounds into four equal sizes (round 5, 10, 15). The model with the spline in specific knots was the best fit and the least complex in terms of the model AIC and BIC (see Figure \ref{fig:delta-aicbic-models-r0} for more details). Random intercepts for participants were included to account for repeated observations. The Average Marginal Effects (AMEs) were broadly similar across the alternative model specifications, suggesting that the substantive conclusions are robust to the variations of model choices (see Figure \ref{fig:ame-comparison-models-r0}). 

\subsection{Polarization Index}
On the other hand, the polarization index was analyzed as a continuous outcome using a linear mixed-effects model with a Gaussian error distribution. Although the index is bounded between 0 and 1, it is a derived continuous measure rather than a proportion representing a number of successes out of a fixed number of trials. We therefore did not assume a binomial sampling distribution. We also explored a beta-distributed mixed-effects model, which is suitable for continuous proportions, but did not find sufficient theoretical or empirical justification to conclude that the beta specification was preferable. We consequently retained the Gaussian specification as the primary model for the polarization index.

\begin{figure}[H]
    \centering
    \includegraphics[width=0.9\linewidth]{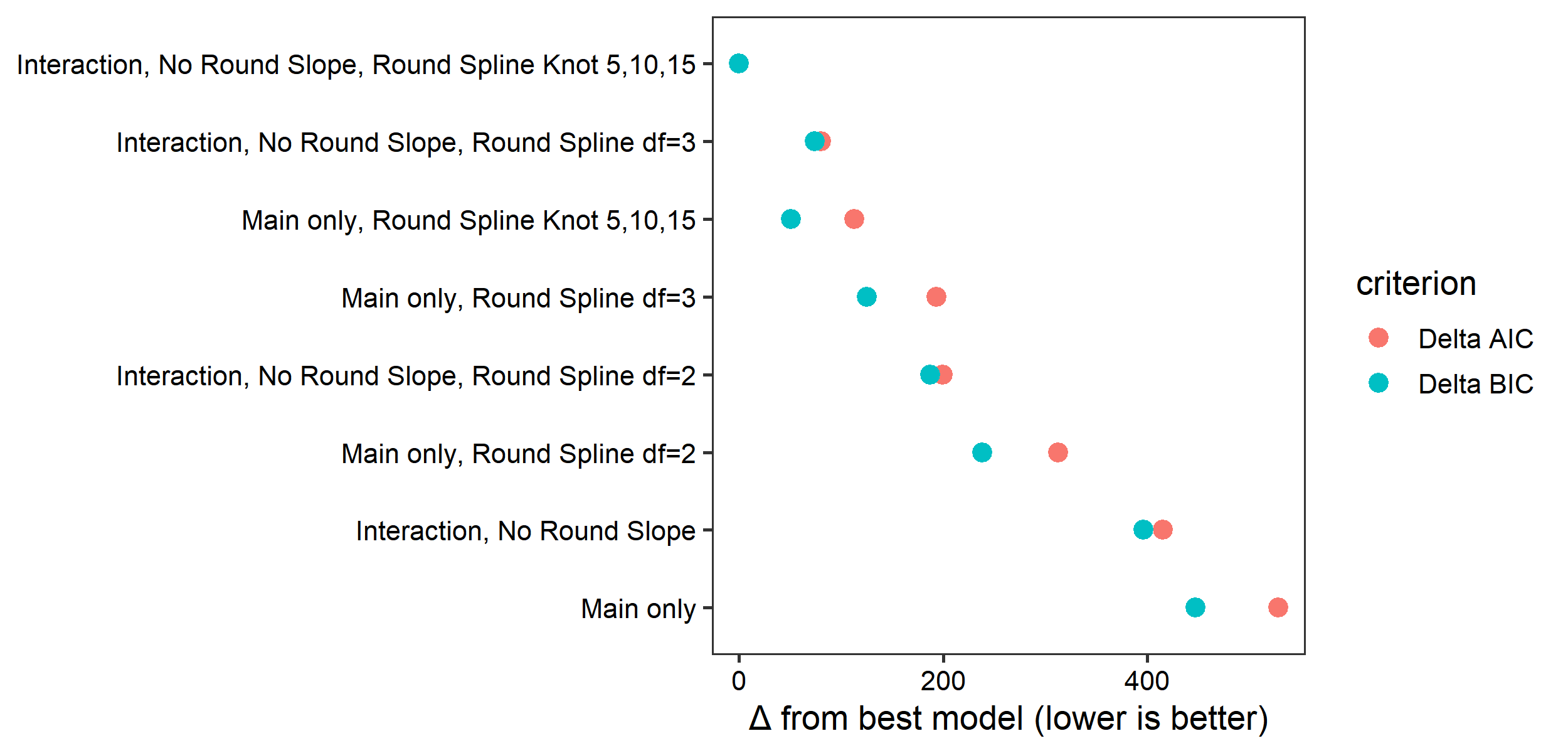}
    \caption{Comparison of AIC BIC across models for predicting Polarization Index}
    \label{fig:delta-aicbic-models-mu}
\end{figure}

\begin{figure}[H]
    \centering
    \includegraphics[width=0.7\linewidth]{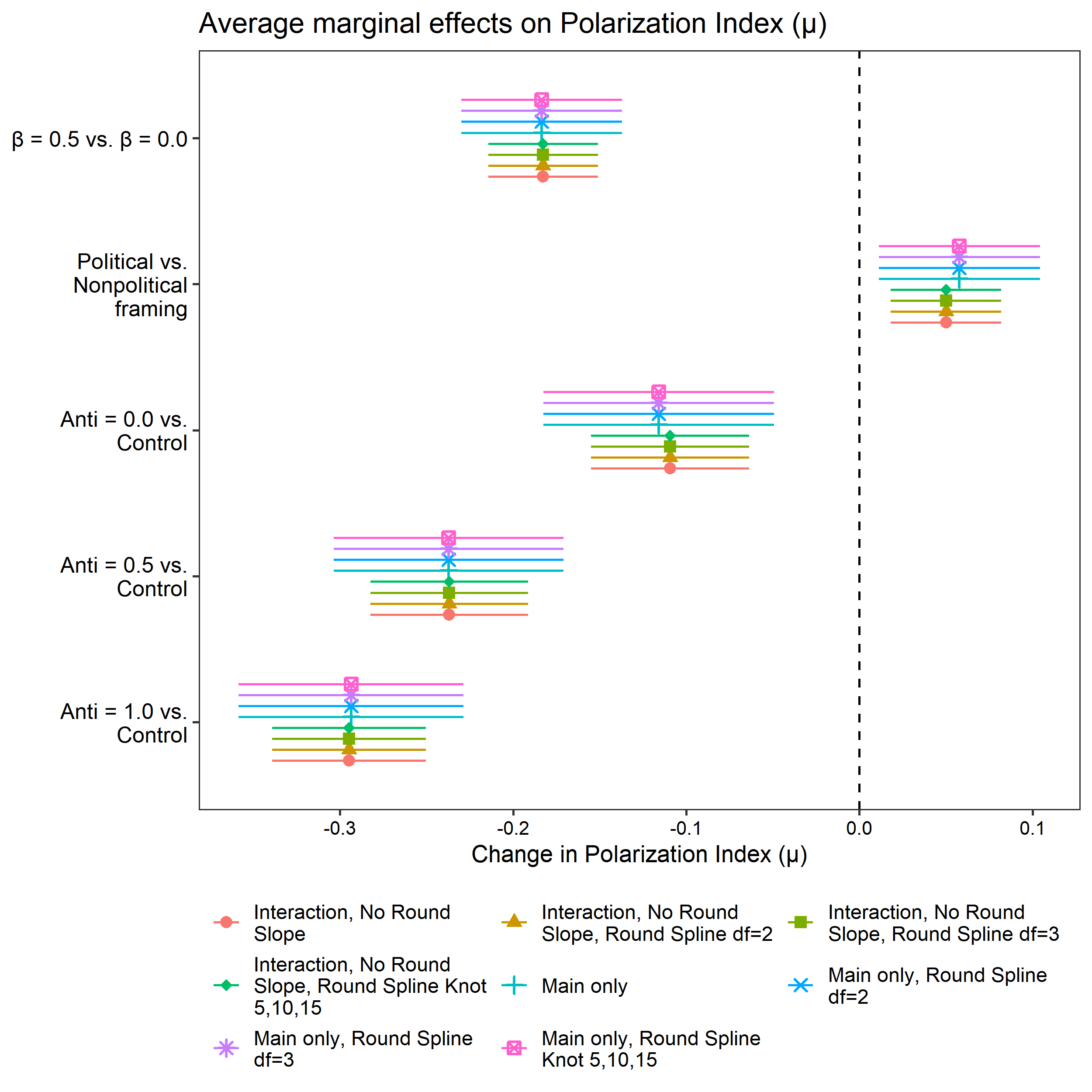}
    \caption{Comparison of Average Marginal Effects (AME) across models for predicting Polarization Index}
    \label{fig:ame-comparison-models-mu}
\end{figure}

\section{Simulations of the computational model}
\label{sec:simulations-model}
To supplement the results of the experiment with insights from simulations, we developed a computational model adjusted to the experimental setup. The model is derived from the original formulation presented in \cite{lipiecki2025Depolarizing}, but it was modified to better capture the situation in which the experiment's participants were placed. The simulation procedure, presented in Algorithm~\ref{alg}, corresponds to our expectations of how people would behave in the experiment. Agents are first partitioned into two factions and assigned initial beliefs; a subset of agents from each faction is randomly selected to behave as anticonformists. Subsequently, agents update their beliefs via a synchronous updating mechanism. Each agent is shown a randomly drawn sample consisting of in-faction and out-faction agents, tuned by $\beta$. Up to this point, the experiment and the model do not diverge; hence, the \textit{Initial position} and \textit{Grouping} stages, see Fig.~\ref{fig:experimental-setup}, are recreated exactly. Naturally, we do not have control over how the participants respond, so the latter part of the algorithm represents an idealized behavior of the participants. If a majority belief exists within the neighborhood, then an anticonformist agent shifts its belief away from majority (to a random belief different from the majority one). In a politically charged scenario, individuals tend to be less influenced by others who hold an opinion that is too different from them. This corresponds to the bounded-confidence mechanism, where an agent updates its belief only when the difference between its state and a neighbouring agent's state is within the confidence bound. A conformist agent adopts the majority belief -- without restriction if bounded confidence is not considered ($\mathcal{B}_C = 0)$, or otherwise ($\mathcal{B}_C = 1)$ contingent on the majority belief not differing from the agent's own belief by more than $1$.

\begin{algorithm}[H]
\caption{Simulation model adjusted to the experimental setup. The algorithm returns the collection $\mathbf{S}_i(t)$ that maps agent index $i\in\{1,...,2M\}$ to its belief at time $t\in\{0,...,T\}$. The input parameters include the size of a single faction $M$, the size of the panel $Q$, between-faction interaction probability $\beta$, anticonformity level $p$ and bounded confidence indicator variable $\mathcal{B}_c$.}
\label{alg}
\footnotesize
\KwIn{$T\in{\mathbb{N}_+}$, $M\in{\mathbb{N}_+}$, $Q\in[1, M-1]$, $\beta\in[0, \frac{1}{2}]$, $p\in[0, 1]$, $\mathcal{B}_c \in\{0, 1\}$}
\KwOut{$\mathbf{S}(t)$}

\tcp{Initialize factions}
$\mathcal{F}_+ \leftarrow \{1, \dots, M\}$\;$\mathcal{F}_- \leftarrow \{M+1, \dots, 2M\}$\;

\For{$i \in \mathcal{F}_+$}{
    $\mathbf{S}_i(0) \leftarrow +1$\;
}
\For{$i \in \mathcal{F}_-$}{
    $\mathbf{S}_i(0) \leftarrow -1$\;
}

\tcp{Draw $\lfloor Mp \rfloor$ agents from each as the anticonformist population}
Randomly select $\mathcal{A}_+ \subset \mathcal{F}_+: |\mathcal{A}_+| = \lfloor Mp \rfloor$\;
Randomly select $\mathcal{A}_- \subset \mathcal{F}_-: |\mathcal{A}_-| = \lfloor Mp \rfloor$\;

\For{$t \leftarrow 1$ \KwTo $T$}{
    \For{$i \in \mathcal{F}_+ \cup \mathcal{F}_-$}{
        Draw a number of out-faction agents to see $k \sim \operatorname{Binomial}(Q, \beta)$\;

        \eIf{$i \in \mathcal{F}_+$}{
            Draw a sample $\mathcal{Q}$ of $Q-k$ agents from $\mathcal{F}_+$ and $k$ agents from $\mathcal{F}_-$ without replacement\;
        }{
            Draw a sample $\mathcal{Q}$ of $Q-k$ agents from $\mathcal{F}_-$ and $k$ agents from $\mathcal{F}_+$ without replacement\;
        }

        \If{$\exists \sigma : |\{j: \mathbf{S}_j(t-1) = \sigma \wedge j \in \mathcal{Q}\}| > \left\lfloor\frac{Q+1}{2}\right\rfloor$}{
            \tcp{A majority belief exists within the neighborhood $\mathcal{Q}$}
            \eIf{$i \in (\mathcal{A}_+ \cup \mathcal{A}_-) \wedge \mathbf{S}_i(t-1) = \sigma$}{
                \tcp{$i$ is an anticonformist}
                $\mathbf{S}_i(t) \leftarrow s$, where $s$ is a random element from the set $\{-1, 0, 1\} \setminus \{\sigma\} $\;
            }{\tcp{$i$ is a conformist}
                \If{$\mathcal{B}_c = 0 \vee (\mathcal{B}_c = 1 \wedge |\mathbf{S}_i(t-1) - \sigma| = 1)$}{
                    $\mathbf{S}_i(t) \leftarrow \sigma$\;
                }
            }
        }
    }
}
\Return $\mathbf{S}(t)$\;
\vspace{0.5cm}
\end{algorithm}

\begin{figure}[H]
    \centering
    \captionsetup{font=footnotesize}
    \begin{subfigure}{\linewidth}
        \centering
            \includegraphics[width=\linewidth]{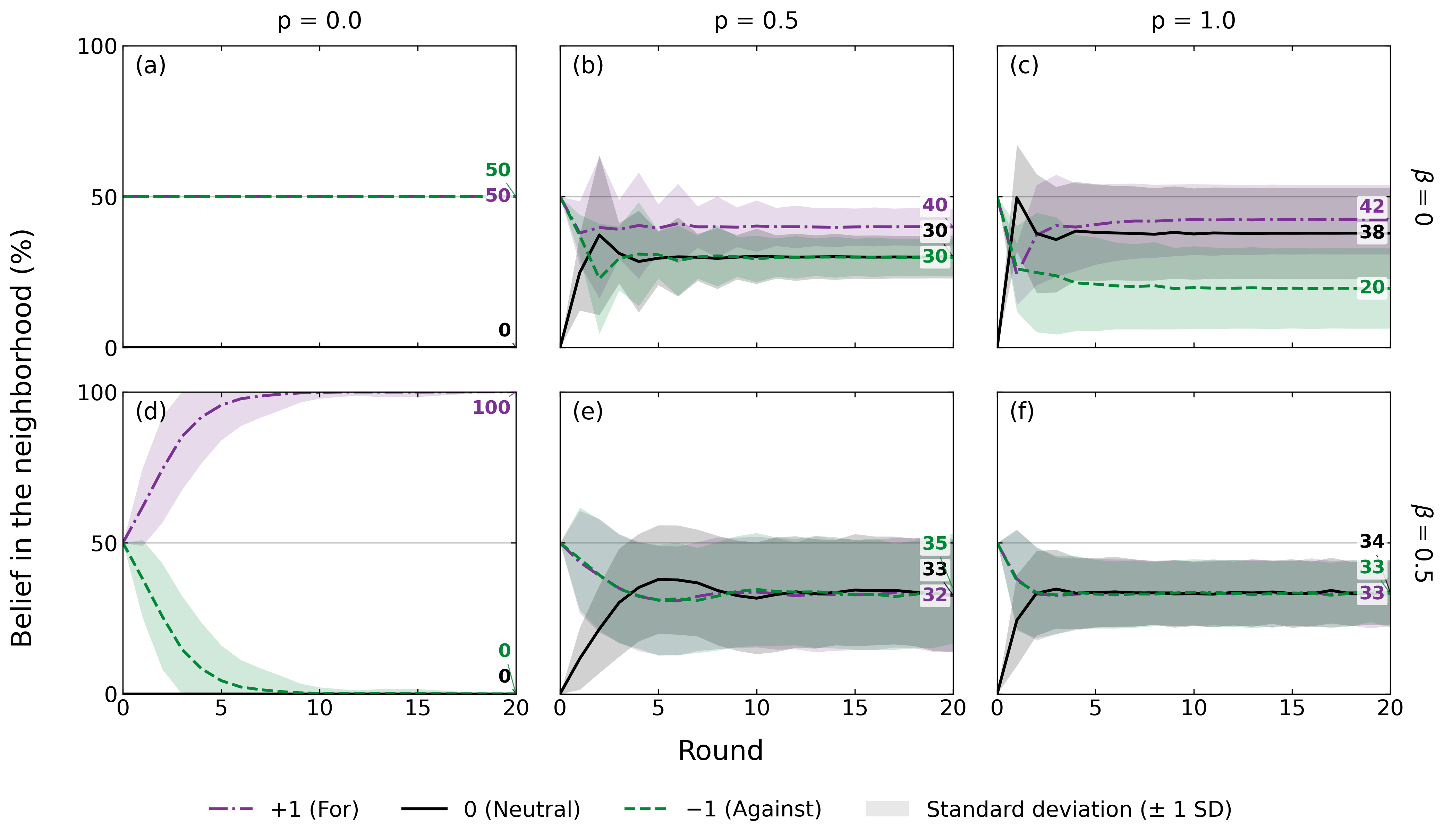}
        \caption{Nonpolitical framing}
        \label{fig:sims-nonpol}
    \end{subfigure}
    \vspace{0.5cm}
    \begin{subfigure}{\linewidth}
        \centering
        \includegraphics[width=\linewidth]{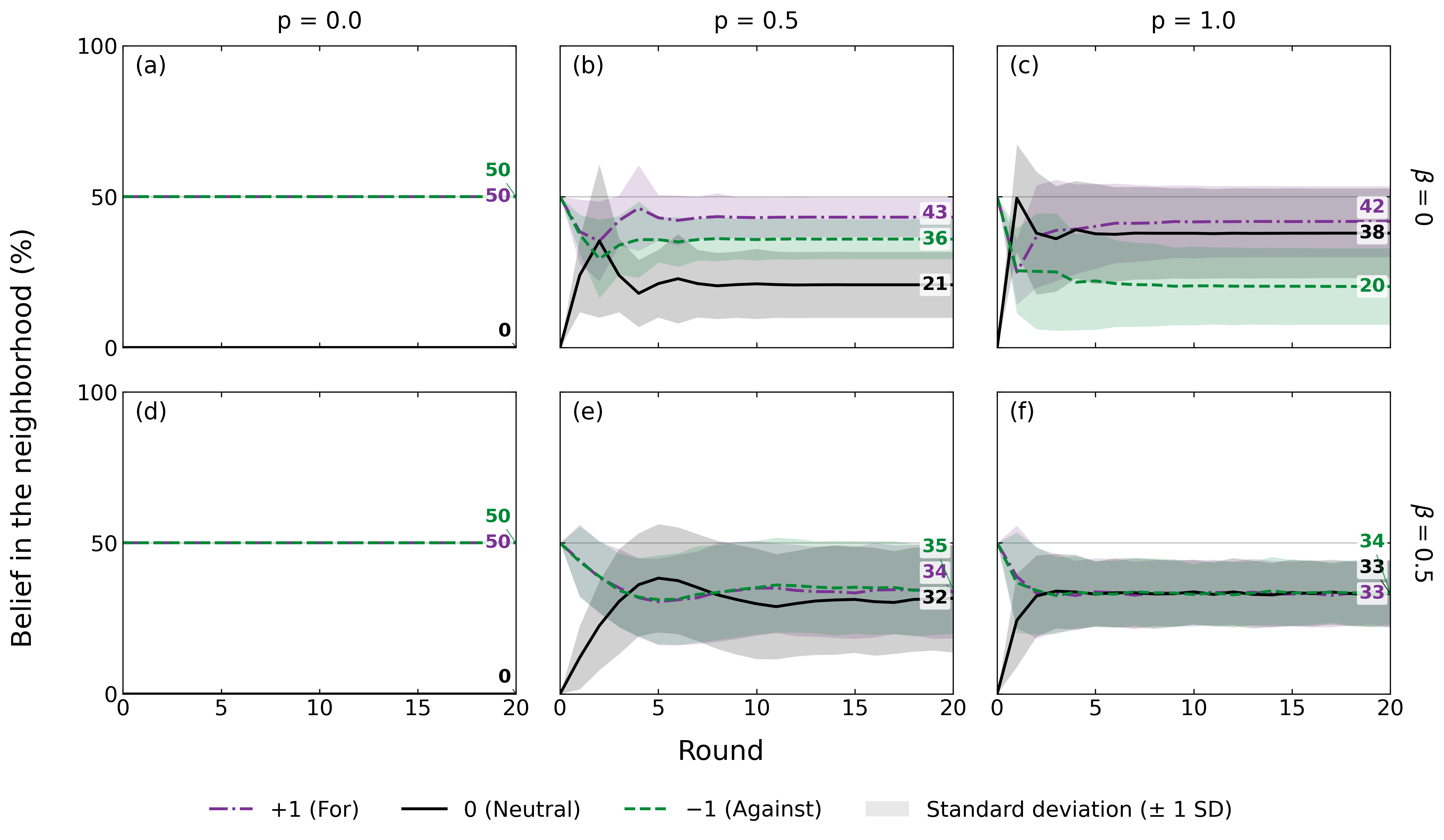}
        \caption{Political framing}
        \label{fig:sims-pol}
    \end{subfigure}
    \caption{Belief distributions from the computational model across different experimental conditions. Panel (a) shows results for the nonpolitical (without bounded confidence), and panel (b) for the political (with bounded confidence) framing. The top row in each panel shows conditions without between-faction interactions ($\beta$ = 0), and the bottom rows with 50-50 chance to encounter participants from the other faction on each round ($\beta$ = 0.5). The left most column corresponds to $p$ = 0, the middle column to $p$ = 0.5, and the right most columnt to $p$ = 1. Markers represent the ensemble average computed across 1000 independent simulations. Since beliefs $+1$ and $-1$ are symmetric, the results for belief $+1$ correspond to the average support across realizations for the extreme belief with higher support after 1000 rounds (and $-1$ corresponds to the average for the extreme belief with lower final support.)}
    \label{fig:sims}
\end{figure}

Figure~\ref{fig:sims} presents the simulation results for $M=4$ agents in each faction, recreating the setup of the experiment. Firstly, note that the nonpolitical and political framing leads to similar results, apart from the case with between-faction interactions $\beta=0.5$ no anticonformity $p=0$, where the nonpolitical framing results in the full support for one of the extreme beliefs (here the simulations converge to either full support for $1$ or $-1$, which in physics is referred to as symmetry breaking). For all other cases with $p=0$, the agents remain with their initial beliefs. The simulation outcomes with no anticonformity qualitatively match the dynamics of participants' responses presented in Fig.~\ref{fig:overall-belief-distributions}. When half of the agents are anticonformists, $p=0.5$ and no between-faction interactions are allowed, $\beta=0$, both framings result in one of the extreme beliefs gaining plurality support. The middle ground belief is tied with the other extreme for the nonpolitical framing, while for the political one the supporters of belief 0 are in minority. With between-faction interactions and $p=0.5$, all beliefs are roughly equally supported. If all agents behave as anticonformists, $p=1$, then in the case of no between-faction interactions, $\beta=0$, still one of the extreme beliefs prevails (42\%), but the support for the middle belief (38\%) is significantly higher than in the case of $p=0.5$. Allowing between-faction interactions in the case of full anticonformity, $\beta=0.5$ and $p=1$, leads to equal support for each belief.

\begin{table}[H]
\centering
\caption{Linear Mixed-Effects Model Predicting Polarization Index (Gaussian; Round Modeled With a Natural Spline, Knots at 5, 10, 15)}
\label{tab:best_gauss}
\begingroup
\footnotesize
\renewcommand{\arraystretch}{0.90}

\begin{tabularx}{\linewidth}{Xcccc}
\toprule
\textbf{Fixed Effects} & \textbf{Estimate} & \textbf{SE} & \textbf{95\% CI} & \textbf{p-value} \\
\midrule
Intercept & 1.143 & 0.035 & [1.075, 1.212] & $< .001^{\text{***}}$ \\
ns(Round, knots = c(5, 10, 15))1 & -0.236 & 0.014 & [-0.264, -0.208] & $< .001^{\text{***}}$ \\
ns(Round, knots = c(5, 10, 15))2 & -0.224 & 0.014 & [-0.251, -0.197] & $< .001^{\text{***}}$ \\
ns(Round, knots = c(5, 10, 15))3 & -0.653 & 0.027 & [-0.705, -0.601] & $< .001^{\text{***}}$ \\
ns(Round, knots = c(5, 10, 15))4 & -0.066 & 0.013 & [-0.090, -0.041] & $< .001^{\text{***}}$ \\
$\beta = 0.5$ & -0.209 & 0.046 & [-0.300, -0.118] & $< .001^{\text{***}}$ \\
Anti = 0.0 & 0.054 & 0.048 & [-0.040, 0.147] & .259 \\
Anti = 0.5 & -0.335 & 0.043 & [-0.420, -0.250] & $< .001^{\text{***}}$ \\
Anti = 1.0 & -0.449 & 0.044 & [-0.535, -0.363] & $< .001^{\text{***}}$ \\
Political framing & -0.061 & 0.048 & [-0.154, 0.032] & .202 \\
$\beta = 0.5 \times$ Anti = 0.0 & -0.444 & 0.066 & [-0.573, -0.316] & $< .001^{\text{***}}$ \\
$\beta = 0.5 \times$ Anti = 0.5 & 0.156 & 0.064 & [0.032, 0.281] & $.014^{\text{*}}$ \\
$\beta = 0.5 \times$ Anti = 1.0 & 0.245 & 0.062 & [0.122, 0.367] & $< .001^{\text{***}}$ \\
$\beta = 0.5 \times$ Political framing & 0.095 & 0.066 & [-0.034, 0.224] & .148 \\
Anti = 0.0 $\times$ Political framing & 0.066 & 0.067 & [-0.066, 0.198] & .325 \\
Anti = 0.5 $\times$ Political framing & 0.109 & 0.067 & [-0.022, 0.239] & .102 \\
Anti = 1.0 $\times$ Political framing & 0.140 & 0.065 & [0.013, 0.267] & $.030^{\text{*}}$ \\
$\beta = 0.5 \times$ Anti = 0.0 $\times$ Political framing & 0.115 & 0.093 & [-0.067, 0.297] & .215 \\
$\beta = 0.5 \times$ Anti = 0.5 $\times$ Political framing & -0.122 & 0.093 & [-0.306, 0.061] & .190 \\
$\beta = 0.5 \times$ Anti = 1.0 $\times$ Political framing & -0.135 & 0.091 & [-0.313, 0.042] & .135 \\

\midrule
\textbf{Random Effects} & \textbf{Variance} & \textbf{SD} & & \\
\midrule
Intercept (nid\_unique) & 0.010 & 0.099 & & \\
Residual & 0.032 & 0.180 & & \\

\midrule
\textbf{Model Fit} & & & & \\
\midrule
Observations & \multicolumn{4}{l}{3,654 (174 neighborhoods $\times$ 21 rounds)} \\
Marginal $R^2$ & \multicolumn{4}{l}{0.496} \\
Conditional $R^2$ & \multicolumn{4}{l}{0.613} \\
AIC & \multicolumn{4}{l}{-1790.0} \\
BIC & \multicolumn{4}{l}{-1653.5} \\
ICC & \multicolumn{4}{l}{0.232} \\
RMSE & \multicolumn{4}{l}{0.18} \\

\bottomrule
\end{tabularx}

\vspace{0.6em}
{\footnotesize
\setlength{\baselineskip}{12pt}
\textit{Note.} Reference categories: $\beta = 0$ (no interaction), Anti = no nudge (control), Nonpolitical framing. SE = standard error; CI = confidence interval. *$p < .05$, **$p < .01$, ***$p < .001$.
\par}
\endgroup
\end{table}

\begin{table}[H]
\centering
\caption{Average Marginal Effects of Demographic Variables on the Probability of an Anticonforming Response}
\label{tab:ame_antic_demog}
\begingroup
\footnotesize
\renewcommand{\arraystretch}{0.90}

\begin{tabularx}{\linewidth}{Xcccc}
\toprule
\textbf{Predictor} & \textbf{AME (pp)} & \textbf{SE} & \textbf{95\% CI} & \textbf{p-value} \\
\midrule
\multicolumn{5}{l}{\textit{Probit GLM}} \\
Age (+10 years) & -0.576 & 0.341 & [-1.245, 0.093] & .091 \\
Education: University degree or more vs. High school diploma or equivalent & 4.252 & 1.042 & [2.209, 6.295] & $< .001^{\text{***}}$ \\
Gender: Woman vs. Man & -5.258 & 0.978 & [-7.176, -3.341] & $< .001^{\text{***}}$ \\
Neighborhood: Suburban vs. Countryside & 0.013 & 1.391 & [-2.714, 2.739] & .993 \\
Neighborhood: Urban vs. Countryside & -3.384 & 1.560 & [-6.442, -0.326] & $.030^{\text{*}}$ \\
Political affiliation (+1 point) & -1.256 & 0.267 & [-1.779, -0.734] & $< .001^{\text{***}}$ \\
\midrule
\multicolumn{5}{l}{\textit{Probit GLMM (neighborhood random intercept)}} \\
Age (+10 years) & -0.232 & 0.365 & [-0.948, 0.484] & .526 \\
Education: University degree or more vs. High school diploma or equivalent & 5.045 & 1.108 & [2.873, 7.217] & $< .001^{\text{***}}$ \\
Gender: Woman vs. Man & -5.316 & 1.064 & [-7.401, -3.230] & $< .001^{\text{***}}$ \\
Neighborhood: Suburban vs. Countryside & -0.056 & 1.461 & [-2.921, 2.808] & .969 \\
Neighborhood: Urban vs. Countryside & -2.527 & 1.631 & [-5.724, 0.670] & .121 \\
Political affiliation (+1 point) & -1.005 & 0.284 & [-1.562, -0.449] & $< .001^{\text{***}}$ \\
\bottomrule
\end{tabularx}

\vspace{0.6em}
{\footnotesize
\setlength{\baselineskip}{12pt}
\textit{Note.} Average marginal effects (AME) on the probability scale, expressed in percentage points, of the probability of an anticonforming round among participants who received the anticonformity tip. Age is centered and measured in decades; political affiliation is centered at the scale midpoint (1 = extremely liberal, 7 = extremely conservative). Categorical predictors are contrasts against the reference categories (Gender = Man, Education = High school diploma or equivalent, Neighborhood = Urban). The GLMM effects are population-level (random effects set to zero). SE = standard error; CI = confidence interval. *$p < .05$, **$p < .01$, ***$p < .001$.
\par}
\endgroup
\end{table}

\end{document}